%% file: main.tex
\pdfoutput=1
\documentclass{article}

\usepackage{PRIMEarxiv}

\usepackage[utf8]{inputenc}
\usepackage[T1]{fontenc}
\usepackage{amssymb}
\usepackage{amsmath}
\usepackage{amsfonts}
\usepackage{booktabs}
\usepackage{makecell}
\usepackage{array}
\usepackage{tabularx}
\usepackage{placeins}
\usepackage{microtype}
\usepackage{graphicx}
\usepackage{fancyhdr}
\usepackage{xspace}
\xspaceaddexceptions{\%}
\usepackage[round]{natbib}
\usepackage{url}
\usepackage{xurl}
\usepackage{hyperref}
\hypersetup{colorlinks=true, linkcolor=blue, citecolor=blue, urlcolor=blue}
\hypersetup{pdftitle={When the Count Becomes the Goal: How Reading Challenges Shift Readers Toward Shorter Books},
  pdfauthor={Zihan Chen, Kaige Gao},
  pdfkeywords={gamification, goal setting, deadlines, game goals and task goals, task choice, goal gradient}}
\graphicspath{{figures/}}

\newcommand{\hyp}[2]{\par\smallskip{\itshape H#1: #2\par}\smallskip}

\input{generated/numbers}
\input{generated/numbers_added}

\title{When the Count Becomes the Goal:\\How Reading Challenges Shift\\Readers Toward Shorter Books}

\author{
  Zihan Chen \\
  Stevens Institute of Technology \\
  Hoboken, NJ, USA \\
  \texttt{zchen61@stevens.edu} \\
  \And
  Kaige Gao \\
  Binghamton University \\
  Binghamton, NY, USA \\
  \texttt{kgao13@binghamton.edu} \\
}

\begin{document}
\maketitle

\input{sections/00_abstract}
\input{sections/01_intro}
\input{sections/02_background}
\input{sections/02_hypothesis_development}
\input{sections/03_data}
\input{sections/04_approach}
\input{sections/05_results}
\input{sections/06_discussion}

\bibliographystyle{plainnat}
\bibliography{references}

\appendix
\counterwithin{table}{section}
\counterwithin{figure}{section}
\renewcommand{\theHtable}{appendix.\Alph{section}.\arabic{table}}
\renewcommand{\theHfigure}{appendix.\Alph{section}.\arabic{figure}}
\input{sections/07_appendix}

\end{document}

%% file: generated/numbers.tex
\newcommand{\NShelf}{228.6~million\xspace}
\newcommand{\NFinishes}{37.8~million\xspace}
\newcommand{\NFinishesLen}{31.7~million\xspace}
\newcommand{\NReaders}{610,464\xspace}
\newcommand{\NReaderYears}{2.0~million\xspace}
\newcommand{\NRaw}{47.1~million\xspace}
\newcommand{\NBooksMeta}{2.4~million\xspace}
\newcommand{\ShareBooksLen}{79\xspace}
\newcommand{\MedianPages}{326\xspace}
\newcommand{\ShareDayOnePre}{30\xspace}
\newcommand{\ShareBackfillPre}{34\xspace}
\newcommand{\ShareTrackedPre}{23\xspace}
\newcommand{\ShareDayOnePost}{10\xspace}
\newcommand{\ShareBackfillPost}{8\xspace}
\newcommand{\ShareTrackedPost}{70\xspace}
\newcommand{\DecPost}{5.3\xspace}
\newcommand{\DecPre}{2.1\xspace}
\newcommand{\DiD}{3.2\xspace}
\newcommand{\DiDse}{0.20\xspace}
\newcommand{\DiDlp}{3.29\xspace}
\newcommand{\PreYearMin}{0.9\xspace}
\newcommand{\PreYearMax}{2.9\xspace}
\newcommand{\PostYearMin}{4.3\xspace}
\newcommand{\PostYearMax}{5.7\xspace}
\newcommand{\DecTwentyEleven}{4.9\xspace}
\newcommand{\PagesShorter}{11\xspace}
\newcommand{\PreSame}{2.6\xspace}
\newcommand{\PostSame}{5.8\xspace}
\newcommand{\PreNoHol}{0.6\xspace}
\newcommand{\DiDNoHol}{3.6\xspace}
\newcommand{\DiDOld}{3.4\xspace}
\newcommand{\DiDEd}{2.9\xspace}
\newcommand{\NSameReaders}{16,811\xspace}
\newcommand{\NCohort}{40,257\xspace}
\newcommand{\DiDCohort}{3.8\xspace}
\newcommand{\DiDPrint}{2.9\xspace}
\newcommand{\PreEbook}{6.4\xspace}
\newcommand{\EbookDiD}{1.27\xspace}
\newcommand{\EbookDiDSE}{1.44\xspace}
\newcommand{\MainMin}{2.9\xspace}
\newcommand{\MainMax}{3.8\xspace}
\newcommand{\PlaceboTen}{0.90\xspace}
\newcommand{\PlaceboTenSE}{0.39\xspace}
\newcommand{\PlaceboFourteen}{0.73\xspace}
\newcommand{\PlaceboFourteenSE}{0.13\xspace}
\newcommand{\LooMin}{2.7\xspace}
\newcommand{\LooMax}{3.7\xspace}
\newcommand{\LooSixteen}{3.1\xspace}
\newcommand{\SplitEarly}{3.2\xspace}
\newcommand{\SplitEarlySE}{0.24\xspace}
\newcommand{\SplitLate}{3.2\xspace}
\newcommand{\ConvMax}{$3\times 10^{-7}$\xspace}
\newcommand{\ConvIter}{1,000\xspace}
\newcommand{\RMFE}{2.6\xspace}
\newcommand{\RMFEsame}{3.6\xspace}
\newcommand{\NRMFE}{80,435\xspace}
\newcommand{\EqDiD}{1.60\xspace}
\newcommand{\EqDiDSE}{0.19\xspace}
\newcommand{\NContribPre}{51,051\xspace}
\newcommand{\NContribPost}{651,133\xspace}
\newcommand{\MonthChangeDec}{2.7\xspace}
\newcommand{\MonthChangeNov}{0.8\xspace}
\newcommand{\MonthChangeMin}{$-$0.7\xspace}
\newcommand{\MonthChangeMax}{1.1\xspace}
\newcommand{\DiDStrict}{3.1\xspace}
\newcommand{\DiDStrictSE}{0.29\xspace}
\newcommand{\RecMin}{2.7\xspace}
\newcommand{\RecMax}{3.7\xspace}
\newcommand{\StartPre}{2.1\xspace}
\newcommand{\StartDiD}{3.6\xspace}
\newcommand{\StartDiDSE}{0.30\xspace}
\newcommand{\StartStrictDiD}{3.0\xspace}
\newcommand{\StartStrictDiDSE}{0.29\xspace}
\newcommand{\StartPreShareTen}{97\xspace}
\newcommand{\BinEarlyPre}{2.3\xspace}
\newcommand{\BinLatePre}{1.8\xspace}
\newcommand{\BinThirtyOnePre}{0.2\xspace}
\newcommand{\BinEarlyChg}{2.6\xspace}
\newcommand{\BinLateChg}{4.4\xspace}
\newcommand{\BinThirtyOneChg}{7.5\xspace}
\newcommand{\LateMinusEarly}{1.86\xspace}
\newcommand{\LateMinusEarlySE}{0.38\xspace}
\newcommand{\ThirtyOneMinusEarly}{5.09\xspace}
\newcommand{\ThirtyOneMinusEarlySE}{0.73\xspace}
\newcommand{\BinEarlyPost}{4.9\xspace}
\newcommand{\BinLatePost}{6.1\xspace}
\newcommand{\BinThirtyOnePost}{7.7\xspace}
\newcommand{\JanChange}{0.67\xspace}
\newcommand{\JanChangeSE}{0.25\xspace}
\newcommand{\DiDLight}{3.6\xspace}
\newcommand{\DiDMedium}{3.5\xspace}
\newcommand{\DiDHeavy}{2.6\xspace}
\newcommand{\UnderDecPre}{15.0\xspace}
\newcommand{\UnderOthPre}{13.6\xspace}
\newcommand{\UnderDecPost}{20.9\xspace}
\newcommand{\UnderOthPost}{17.6\xspace}
\newcommand{\UnderChg}{1.70\xspace}
\newcommand{\UnderChgSE}{0.12\xspace}
\newcommand{\GraphicChg}{0.65\xspace}
\newcommand{\GraphicChgSE}{0.09\xspace}
\newcommand{\ShortChg}{0.62\xspace}
\newcommand{\ShortChgSE}{0.08\xspace}
\newcommand{\ChildChg}{0.37\xspace}
\newcommand{\ChildChgSE}{0.10\xspace}
\newcommand{\RomanceChgSE}{0.13\xspace}
\newcommand{\HolidayChg}{0.20\xspace}
\newcommand{\HolidayChgSE}{0.09\xspace}
\newcommand{\RomanceLoss}{1.13\xspace}
\newcommand{\SurgeBooksPre}{8.5\xspace}
\newcommand{\SurgePagesPre}{7.7\xspace}
\newcommand{\SurgeGapPre}{0.8\xspace}
\newcommand{\SurgeBooksPost}{12.3\xspace}
\newcommand{\SurgePagesPost}{9.8\xspace}
\newcommand{\SurgeGapPost}{2.5\xspace}
\newcommand{\SurgeChange}{1.7\xspace}
\newcommand{\SurgeChangeSE}{0.2\xspace}
\newcommand{\BunchPre}{1.3\xspace}
\newcommand{\BunchPost}{8.1\xspace}
\newcommand{\BunchChange}{6.7\xspace}
\newcommand{\BunchChangeSE}{1.7\xspace}
\newcommand{\BunchPlaceboChange}{$-$0.2\xspace}
\newcommand{\BunchPlaceboChangeSE}{1.7\xspace}
\newcommand{\BunchTwentyEleven}{5.8\xspace}
\newcommand{\BunchTwentySixteen}{11.0\xspace}
\newcommand{\BunchPreYearMin}{$-$0.9\xspace}
\newcommand{\BunchPreYearMax}{3.7\xspace}
\newcommand{\BunchWinMin}{5.2\xspace}
\newcommand{\BunchWinMax}{7.1\xspace}
\newcommand{\BunchFiftyPre}{12\xspace}
\newcommand{\BunchFiftyPost}{18\xspace}
\newcommand{\BunchHundredPre}{10\xspace}
\newcommand{\BunchHundredPost}{27\xspace}
\newcommand{\BunchPrecisePost}{6.6\xspace}
\newcommand{\BunchPreciseChange}{7.0\xspace}
\newcommand{\BunchPreciseChangeSE}{5.4\xspace}
\newcommand{\RatingDec}{$-$0.002\xspace}
\newcommand{\RatingDecSE}{0.001\xspace}
\newcommand{\RatingDecLo}{$-$0.004\xspace}
\newcommand{\RatingDecHi}{$-$0.001\xspace}
\newcommand{\RatingDecCtrl}{0.005\xspace}
\newcommand{\RatingLen}{0.14\xspace}
\newcommand{\MeanRating}{3.87\xspace}
\newcommand{\RatingDecPre}{$-$0.002\xspace}
\newcommand{\RatingDecPreSE}{0.003\xspace}
\newcommand{\SurgeBooksChg}{3.9\xspace}
\newcommand{\SurgeBooksChgSE}{0.6\xspace}
\newcommand{\SurgePagesChg}{2.1\xspace}
\newcommand{\SurgePagesChgSE}{0.7\xspace}
\newcommand{\SizeShare}{44\xspace}
\newcommand{\SizeShareSE}{10\xspace}
\newcommand{\SizeShareLo}{28\xspace}
\newcommand{\SizeShareHi}{73\xspace}
\newcommand{\EffortShare}{56\xspace}
\newcommand{\DecShare}{9.0\xspace}
\newcommand{\YearImplied}{0.3\xspace}
\newcommand{\MonthEndChg}{0.02\xspace}
\newcommand{\MonthEndChgSE}{0.15\xspace}
\newcommand{\DecEndChg}{5.59\xspace}
\newcommand{\DecEndChgSE}{0.44\xspace}
\newcommand{\EndDiff}{5.61\xspace}
\newcommand{\EndDiffSE}{0.46\xspace}
\newcommand{\MonthEndMin}{$-$0.5\xspace}
\newcommand{\MonthEndMax}{0.8\xspace}
\newcommand{\NovEndChg}{1.21\xspace}
\newcommand{\NovEndChgSE}{0.47\xspace}

%% file: generated/numbers_added.tex
\newcommand{\GapYrSeven}{2.6\xspace}
\newcommand{\GapYrEight}{2.9\xspace}
\newcommand{\GapYrNine}{0.9\xspace}
\newcommand{\GapYrTen}{2.5\xspace}
\newcommand{\PreTestChi}{22.3\xspace}
\newcommand{\EventMin}{1.8\xspace}
\newcommand{\EventMax}{3.4\xspace}
\newcommand{\EventClosest}{1.36\xspace}
\newcommand{\EventClosestSE}{0.46\xspace}
\newcommand{\JointDiff}{4.82\xspace}
\newcommand{\JointDiffSE}{0.50\xspace}
\newcommand{\JointChi}{93.8\xspace}
\newcommand{\GradNovA}{0.8\xspace}
\newcommand{\GradNovB}{1.7\xspace}
\newcommand{\GradDecA}{2.3\xspace}
\newcommand{\GradDecB}{2.9\xspace}
\newcommand{\GradDecC}{3.2\xspace}
\newcommand{\GradDecD}{4.6\xspace}
\newcommand{\GradDecE}{7.6\xspace}
\newcommand{\SGradNovA}{1.1\xspace}
\newcommand{\SGradDecD}{5.3\xspace}
\newcommand{\StartLastMinusFirst}{2.82\xspace}
\newcommand{\StartLastMinusFirstSE}{0.66\xspace}
\newcommand{\PagesThirtyOne}{24\xspace}
\newcommand{\CohBooksChg}{3.5\xspace}
\newcommand{\CohBooksChgSE}{0.9\xspace}
\newcommand{\CohPagesChg}{1.3\xspace}
\newcommand{\CohPagesChgSE}{0.8\xspace}
\newcommand{\CohGapChg}{2.2\xspace}
\newcommand{\CohGapChgSE}{0.3\xspace}
\newcommand{\SameGapChg}{2.1\xspace}
\newcommand{\SameGapChgSE}{0.3\xspace}
\newcommand{\AltGapMin}{1.4\xspace}
\newcommand{\AltGapMax}{2.0\xspace}
\newcommand{\JanNovPre}{15.0\xspace}
\newcommand{\JanNovPost}{6.2\xspace}
\newcommand{\JanNovGapChg}{2.6\xspace}
\newcommand{\JanNovGapChgSE}{0.2\xspace}
\newcommand{\EqShareBooksChg}{0.27\xspace}
\newcommand{\EqShareBooksChgSE}{0.14\xspace}
\newcommand{\EqShareWedge}{0.16\xspace}
\newcommand{\EqShareWedgeSE}{0.02\xspace}
\newcommand{\EqCohWedge}{0.24\xspace}
\newcommand{\EqCohWedgeSE}{0.03\xspace}
\newcommand{\StartDiDlp}{3.67\xspace}
\newcommand{\StartStrictDiDlp}{3.04\xspace}
\newcommand{\RoundEndDiff}{1.15\xspace}
\newcommand{\RoundEndDiffSE}{0.71\xspace}
\newcommand{\LateEarlyPreMin}{0.6\xspace}
\newcommand{\LateEarlyPreMax}{1.3\xspace}
\newcommand{\LateEarlyPostMin}{0.7\xspace}
\newcommand{\LateEarlyPostMax}{2.8\xspace}
\newcommand{\LateEarlyChg}{2.35\xspace}
\newcommand{\LateEarlyChgSE}{0.37\xspace}
\newcommand{\LastStep}{3.22\xspace}
\newcommand{\LastStepSE}{0.76\xspace}
\newcommand{\LastStepNoHigh}{1.27\xspace}
\newcommand{\LastStepNoHighSE}{0.70\xspace}
\newcommand{\ThirtyOneEqual}{4.37\xspace}
\newcommand{\LateVsNovMin}{2.6\xspace}
\newcommand{\WJanNov}{1.90\xspace}
\newcommand{\WJanNovSE}{0.24\xspace}
\newcommand{\WPrevYear}{1.98\xspace}
\newcommand{\WPrevYearSE}{0.29\xspace}
\newcommand{\FirstKept}{3.40\xspace}
\newcommand{\FirstKeptSE}{0.18\xspace}
\newcommand{\WeekdayDiD}{3.31\xspace}
\newcommand{\WeekdayDiDSE}{0.20\xspace}
\newcommand{\StartBothSE}{0.34\xspace}
\newcommand{\StartBothPct}{3.8\xspace}
\newcommand{\NStartBoth}{47,305\xspace}
\newcommand{\CarryLenChg}{2.5\xspace}
\newcommand{\CarryLenChgSE}{0.6\xspace}
\newcommand{\RoundBelowDiff}{0.37\xspace}
\newcommand{\RoundBelowDiffSE}{0.63\xspace}

%% file: sections/00_abstract.tex
\begin{abstract}
Digital platforms often state user goals as counts and give every completed unit the same credit. Users can reach such a goal by doing more or by choosing smaller units, and it remains unclear how the second response depends on the time left before the goal closes. Using \NFinishes book completions recorded by \NReaders Goodreads readers, we examine how the books that readers finish and start changed after the platform introduced an annual Reading Challenge. Within the same reader and year, December books were \DecPre\% shorter than the reader's other books before the challenge and \DecPost\% shorter once it existed, and the books that readers started in December became shorter as well. The change grew as the December~31 deadline approached and was largest on the last day of the year. No comparable change appeared at the ends of other months. Across the platform, the December count of finished books grew relative to the pages those books contained. Our findings identify the time remaining before a deadline as a condition under which a count goal changes the task that users choose, and they show why platforms should evaluate count-based goal features near their deadlines.
\end{abstract}

\keywords{gamification \and goal setting \and deadlines \and game goals and task goals \and task choice \and goal gradient}

%% file: sections/01_intro.tex
\section{Introduction}
\label{sec:intro}

Digital platforms often ask users to pursue a goal that is stated as a count. Reading platforms count books, fitness applications count workouts, and language applications count lessons. A count goal gives every completed unit the same credit and displays progress toward a target, and users can respond to it in two ways. The first is effort. Specific goals lead people to spend more time and to persist, and effort rises as a goal comes closer \citep{locke2002building,kivetz2006goal,goes2016incentive}. The second is task choice. Users can change what they do to earn the credit \citep{anderson2013steering,tseng2024rethinking}, and when units differ in size, a user can reach the count by choosing units that take less time to complete. Platforms rely on the first response. They offer count goals to raise an activity and evaluate the features by the same counts, and a large body of evidence shows that such features raise how much users do \citep{hamari2017badges,ho2023fun,bojd2022gamified}.

A deadline changes the relative cost of these two responses. Early in a goal period, a user who is behind can catch up later by doing more at the usual pace. As the deadline approaches, the time for additional effort runs out, while a smaller unit can still be completed. One platform has given this advice itself. On December~5, 2016, Goodreads addressed members ``racing toward the end of our 2016 Reading Challenge and falling a little short'' and listed 25 books, ``all under 200 pages long'' \citep{goodreads2016short}. Research on gamified systems has examined the fit between a game goal and the task it is meant to encourage as a property of the design, determined by what the game counts and rewards \citep{liu2017toward,tseng2024rethinking}. It has not examined whether that fit varies within a goal period. If task choice depends on the time remaining, the same design may leave the task unchanged for most of a goal period and change it near the end. Existing evidence on what counted contributions contain points in both directions. Badges for the cumulative number of reviews were followed by more reviews and shorter ones \citep{zhang2026introduction}, whereas users near a round reputation total wrote longer posts \citep{zhang2023zero}, and neither setting has a fixed deadline. Taken together, these observations leave the relationship between a count goal, effort, and task choice unsettled.

Previous research has documented that users do more as a goal comes closer \citep{kivetz2006goal,goes2016incentive,vonrechenberg2016goals,zhang2023zero} but stops short of examining which units they choose when time, and not only the number of units, runs short. If task choice responds only to the count itself, users should favor smaller units by a similar amount whenever the goal is in force, and the end of the goal period should not stand out. If it also responds to the deadline, the shift toward smaller units should be stronger before the goal closes, grow as the remaining time shrinks, and be absent at dates on which no goal closes. This contrast raises our research question: does the shift toward smaller units under a count goal with equal credit grow as the deadline approaches?

To answer this question, we analyze \NFinishes dated book completions recorded by \NReaders Goodreads readers between 2008 and 2016 \citep{wan2018item,wan2019fine}. Goodreads introduced an annual Reading Challenge in January 2011, in which a member pledges a number of books to finish by December~31 and every finished book adds one to the count \citep{goodreads2011challenge}. We treat its introduction as a break and compare, within each reader and year, the books finished in December with the reader's other books, before and after the challenge existed. The estimates describe all readers who recorded books, whether or not they joined the challenge. We find that the books readers finished in December became shorter relative to their other books once the challenge existed. The books they started in December became shorter as well. The change grew as December~31 approached and was largest on the last day of the year. No comparable change appeared at the ends of other months, and the change had largely receded by the first days of January. Across the platform, the December count of finished books also grew relative to the pages those books contained. We label this pattern \textit{deadline substitution}, a shift toward smaller counted units that occurs when little time remains before a count goal closes.

Our study makes three main contributions. First, we identify the time remaining in a goal period as a boundary condition of research on game goals and task goals, which examines the fit between the two as a property of the design \citep{liu2017toward,tseng2024rethinking}. Second, we distinguish the effort response to goal proximity from the task-choice response. Prior work measures proximity in units and the response as the amount of activity \citep{kivetz2006goal,goes2016incentive}, and we show that proximity in time is related to which units users complete. Finally, we offer practical guidance for platforms that evaluate goal features by their counts. Near a deadline, a count can rise faster than the activity it is meant to capture, so the size of the counted units should be examined alongside their number.

%% file: sections/02_background.tex
\section{Theoretical background}
\label{sec:background}

\subsection{Count goals and user activity on digital platforms}

Gamified information systems use game design elements in non-game tasks \citep{liu2017toward}. A common element is a numeric goal with a progress display, in which a user works toward a count of discrete actions such as books, workouts, lessons, or answers. Reviews of empirical studies find positive effects of game elements in most of the work they cover, with effects that depend on the context and on the users \citep{hamari2014does,tobon2020gamification}. A systematic review of gamification and online consumer decisions, for example, reports that 29 of the 36 empirical papers it covers find an influence of game elements on consumer engagement and decisions \citep{tobon2020gamification}.

Field evidence supports this conclusion for several elements. Badges increased user activity in a peer-to-peer trading service \citep{hamari2017badges}, symbolic awards increased retention among new Wikipedia editors \citep{gallus2017fostering}, and badges and leaderboards raised sales in a shopping mall \citep{ho2023fun}. Incentives and performance feedback raised the amount of user-generated content \citep{burtch2018stimulating,huang2019motivating}. Gamified affordances such as rewards and competition raised retention in a mobile payment application \citep{zhang2023improve}, and gamified challenges helped members of an online community lose weight \citep{bojd2022gamified}. These studies show that game elements and incentives change how much users do. Badges awarded for a number of actions also change the mix of activities that users pursue \citep{anderson2013steering}, which indicates that such goals can change what users do as well.

The effects of these features differ across users and designs. Leaderboards on fitness wearables raised the daily steps of sedentary users and lowered those of highly active users \citep{hydari2023health}. In an online gamified competition, the feedback that motivated exercisers depended on how active they were \citep{yang2023compete}, and cooperation and competition between users of a fitness application had different effects on exercise \citep{zhang2023explaining}. In an online course, gamified feedback improved learning only when it matched the learner's goal orientation \citep{leung2023could}. In a virtual community, a member's status standing weakened the link between virtual rewards and continued contribution \citep{dong2020continuous}. This variation has led researchers to ask when the activity that a feature rewards serves the purpose of the system, and this question is usually framed as the relationship between two goals.

\citet{liu2017toward} argue that gamified systems should serve an instrumental outcome and an experiential outcome, and that game design elements should fit the target task. \citet{tseng2024rethinking} develop this idea into a distinction between two goals that users pursue at once. The \textit{game goal} is the objective set by the game mechanics, such as a number of points. The \textit{task goal} is the objective of the underlying activity, such as learning. Game goals are specific and task goals are abstract, so users tend to attend to the game goal. A survey of users of a language-learning application likewise finds that competitive feedback draws users' attention to game goals \citep{chen2026gamification}. When users perceive the two goals as inconsistent, they may serve the game goal at the expense of the task goal. \citet{tseng2024rethinking} describe two forms of this behavior. In technology maladaptation, users manipulate the technology behind the game. In gamified task maladaptation, users alter the task itself without breaking any rule, as when runners choose downhill routes to keep a high recorded speed.

This work shows that a game goal can change how users carry out a task. It treats the misalignment between the two goals as an attribute of a design that users perceive. The survey in \citet{tseng2024rethinking} measures perceived misalignment once for a system, and their experiment sets it through the rules of each round. Their survey did not support a direct relationship between perceived misalignment and gamified task maladaptation. Whether the influence of a game goal on the task varies over the course of a goal period has not been examined. The next two subsections review what is known about the two responses that a count goal can draw: a change in what each counted contribution contains, and a change in the amount of activity as the goal comes closer.

\subsection{Counts and the content of contributions: From produced units to chosen units}

A smaller set of studies examines what happens to each counted contribution when a platform rewards the number of contributions. The evidence indicates that the answer depends on how credit is earned. Where credit depends on the number of contributions alone, each contribution tends to contain less. \citet{burtch2018stimulating} find that financial incentives increase the volume of online reviews more than their length, whereas social norms have a greater effect on length. When a review platform began paying for reviews, the reviews became more positive and their quality declined \citep{khernamnuai2018extrinsic}. On TripAdvisor, badges awarded for the cumulative number of reviews were followed by more reviews and by reviews that were about 10\% shorter, relative to reviews of the same restaurants on Yelp \citep{zhang2026introduction}. When GitHub removed the counters that displayed developers' streaks of daily activity, days on which developers made a single contribution became less common \citep{moldon2021gamification}, a pattern consistent with contributions that had been made to keep a streak. A ranking can have a similar effect on the size of contributions. On a medical crowdfunding site, a top-donor leaderboard came with smaller contributions per donor \citep{stratopoulos2024engagement}.

Where credit depends on how others judge each contribution, the pattern differs. On Stack Overflow, reputation depends on votes from other users. Users whose reputation approached a round number posted more often and wrote longer posts that were more likely to be accepted \citep{zhang2023zero}, and badges raised both the quantity and the quality of contributions \citep{wang2026game}. Peer feedback does not always sustain quality. In another question-and-answer community, upvotes were negatively related to the continued contribution of high-quality knowledge \citep{wang2022which}. The tension between more contributions and better ones also appears outside content platforms. A gamified system for reporting phishing emails had to balance widespread reporting against accurate reporting \citep{jensen2022improving}, and design contests in online labor markets produced lower-quality work than contracts \citep{chan2026contest}. Table~\ref{tab:lit} summarizes the studies closest to ours.

Research on incentives and measurement in organizations explains why a count can separate from the work behind it. When only one dimension of a job is measured and rewarded, effort moves toward that dimension \citep{holmstrom1991multitask,kerr1975folly}. A measure that becomes a target tends to lose its value as a measure \citep{goodhart1984monetary,campbell1979assessing,strathern1997improving}, and people change their behavior in response to being measured \citep{espeland2007rankings}. In public agencies judged by numerical outputs, staff have reason to raise the outputs whether or not doing so serves the agency's purpose, a response known as goal displacement \citep{merton1940bureaucratic,bohte2000goal}. \citet{warner1968goal} argue that displacement is most likely where an organization's goals are intangible. In these accounts an employer, an agency, or a ranking body sets and rewards the measure.

The count goals on consumer platforms differ in two respects. The user sets the number, and no payment depends on it. Research on self-tracking shows that people quantify their own activities for purposes of their own \citep{choe2014understanding}. Even so, goal setting can narrow attention and lead people to neglect areas outside the goal \citep{ordonez2009goals}, and measuring a personal activity can change how people experience it \citep{etkin2016hidden}. A further difference concerns the units themselves. In the settings reviewed above, users produce each contribution and decide how much to put into it. Under a reading goal, the units already exist in different sizes, and the user chooses among them. It remains unclear how strongly a self-set, unpaid count relates to the size of the units a user chooses, and whether any such relationship varies over a goal period. This question directs attention to research on goal proximity.

\begin{table}[htbp]
\centering
\caption{Selected studies of count-based incentives and the content of contributions}
\label{tab:lit}
\footnotesize
\par\smallskip
\begin{tabularx}{\textwidth}{@{}>{\raggedright\arraybackslash}p{2.9cm}>{\raggedright\arraybackslash}p{3.4cm}>{\raggedright\arraybackslash}X>{\raggedright\arraybackslash}p{2.3cm}@{}}
\toprule
Study & Setting and credit rule & Finding on each contribution & Fixed deadline \\
\midrule
\citet{burtch2018stimulating} & Online reviews; payment or social norms & Payment raised review volume more than review length & No \\
\citet{khernamnuai2018extrinsic} & Online reviews; payment for reviews & Reviews more positive; lower quality & No \\
\citet{zhang2026introduction} & TripAdvisor; badges for the cumulative number of reviews & More reviews; reviews about 10\% shorter & No \\
\citet{zhang2023zero} & Stack Overflow; reputation from other users' votes & Near round totals, more posts; longer posts & No \\
\citet{wang2026game} & Stack Overflow; badges & Higher quantity and quality of contributions & No \\
\citet{stratopoulos2024engagement} & Medical crowdfunding; top-donor leaderboard & Smaller contributions per donor & No \\
\citet{moldon2021gamification} & GitHub; counter of consecutive days with a contribution & After removal, fewer days with a single contribution & Daily; timing within a goal period not examined \\
\citet{jafari2020investigating} & Goodreads Reading Challenge; one credit per book & More books recorded in participation years; length not examined & Yes; timing not examined \\
\citet{dera2024embarking} & Online reading challenges; interviews & Some participants reported choosing thinner books & Yes; timing not examined \\
This study & Goodreads Reading Challenge; one credit per book & Length of books finished and started near the deadline & Yes; time remaining is the focus \\
\bottomrule
\end{tabularx}
\end{table}

\subsection{Goal proximity: From units remaining to time remaining}

Research on goal pursuit shows that people work harder as a goal comes closer. The goal-gradient hypothesis holds that effort increases with proximity to a goal \citep{hull1932goal}. Customers in a loyalty program accelerated their purchases as they approached a reward \citep{kivetz2006goal}. Motivation tends to be higher near the end of goal pursuit than in the middle \citep{bonezzi2011stuck}, and attention to what remains to be done sustains effort among people who are committed to a goal \citep{koo2008dynamics}. Online communities show the same pattern. Members of a knowledge exchange contributed more before reaching the next rank and less afterward \citep{goes2016incentive}, and users of a question-and-answer community became more active in the days before they earned a badge \citep{vonrechenberg2016goals}. Closeness to the next privilege level has a curvilinear relationship with continued contribution \citep{chen2022impact}, and where a payment depends on a threshold, users contribute less once they have reached it \citep{he2023motivating}. In these studies, proximity refers to the number of units that remain, and the response is measured mainly as the amount of the same activity.

A deadline adds a second kind of proximity. Two users can be equally close to a goal in units and have very different amounts of time in which to complete them. Evidence on deadlines comes mostly from paid work. Sales rise at the end of the fiscal year when compensation depends on annual totals \citep{oyer1998fiscal}, and salespeople adjust the timing and pricing of deals to the quarter in which a sale counts \citep{larkin2014cost}. Agents also time the reporting of performance outcomes to maximize their awards \citep{courty2004empirical}. These studies document shifts in timing and reporting where pay depends on the number. Time limits matter on platforms as well. The length of the time window has been analyzed as a design variable in gamified online learning \citep{gao2025clocking}, and offers limited to a short period create time pressure and raise impulse purchases on shopping platforms \citep{liang2023online}. Evidence on how the time remaining before a deadline relates to the size of the units that users choose under an unpaid count goal is lacking.

Online reading challenges bring unit size and time remaining into the same decision. The goal is a count, every book earns the same credit, books vary widely in length, and the goal closes on a fixed date. Evidence on reading goals mostly concerns the number of units read. In a randomized trial on an English-learning application, a reading contest with rankings and prizes raised the number of stories that students completed, during the contest and twelve weeks after it ended \citep{palikot2026contests}. \citet{jafari2020investigating} find that Goodreads members recorded more books in the years in which they joined the challenge than in other years. They note that the difference may reflect greater motivation or more diligent updating of shelves. \citet{dera2024embarking} interviewed 20 adolescents who took part in online reading challenges. The participants described reading more, and some said that they chose thinner or easier books to stay on track.

These studies show that reading goals are associated with more completed or recorded units and that some participants change which books they choose. They do not show whether the change in book choice is visible across a platform's members or when in the goal period it occurs. An annual reading pledge therefore offers a setting in which to examine whether the shift toward smaller units under a count goal with equal credit grows as its deadline approaches.

%% file: sections/02_hypothesis_development.tex
\section{Hypothesis development}
\label{sec:hypotheses}

We develop our hypotheses in three steps. We first establish why the year-end deadline of a count goal should lead readers to finish shorter books (H1a). We then explain why the same change should appear at the point of choice, in the books that readers start (H1b). Finally, we develop a prediction about how the change varies with the time remaining before the deadline (H2). Together, these hypotheses test whether a count goal with equal credit changes the books that readers choose, whether the change reflects choice and not only the timing of finishes, and whether it follows the deadline.

\subsection{The year-end deadline and the length of books readers finish}
\label{sec:mechanism}

We begin with the reason a self-set count should move readers at the end of the year. The Reading Challenge has the two-goal structure described by \citet{tseng2024rethinking}. The pledged number of books is the game goal, and the reading that the feature is meant to encourage is the task goal. Goodreads introduced the challenge with the words ``many of us hope to read more this year'' \citep{goodreads2011challenge}. We therefore take the amount read as the activity that the count is meant to capture. A member's own purpose can differ. A member who wants to finish many different books loses nothing by choosing a short one. A shorter book therefore marks a difference between the count and the amount read, and it does not by itself mark a loss to the member. The pledge carries no payment, but a goal can motivate behavior without one. Goals act as reference points, and people who fall just short of a goal experience the shortfall as a loss \citep{heath1999goals}. A goal that a person sets for herself works in the same way, because it holds her later behavior to a standard that she does not want to miss \citep{koch2011self}. Round numbers are often such standards \citep{pope2011round,allen2017reference}, and users of a knowledge-sharing platform change their contributions as their points approach a round number \citep{zhang2023zero}. Losses also weigh more than gains in online settings, where contributors to a question-and-answer site reacted about twice as strongly to reputational losses as to gains \citep{shankar2022online}. In the challenge, the pledge is also visible to friends through the progress display. A member who is behind on the pledge late in the year therefore has a reason to add books to the count before December~31.

A member can add books to the count in three ways. Goal-setting theory holds that goals raise effort and persistence and that they prompt people to look for strategies that reach the goal \citep{locke2002building}. In the challenge, greater effort means more time spent reading, and greater persistence means finishing books that are already under way instead of setting them aside. A change in strategy means choosing books that take less time to finish. Two features of the challenge make the third response available. Every finished book adds one to the count, and books differ widely in length, so the reading time needed to earn one unit of credit increases with the length of the book. This choice differs from the one that contributors face on a review site. A reviewer who wants to add to a count can write less in each review \citep{zhang2026introduction}, whereas the length of a book is fixed before the reader selects it. What the reader can adjust is which book to take up next. When users perceive a game goal and a task goal as inconsistent, they may alter the task to serve the game goal without breaking any rule \citep{tseng2024rethinking}, and choosing a shorter book is a change of this kind.

We expect this response to matter mainly at the end of the year. For most of the year, a reader who is behind can catch up later at her usual pace, so the pledge does not restrict which book she reads next. In December the remaining time is limited, and some readers can reach their pledges only if the next books they finish take little time. Consider a reader who has finished 28 of 30 pledged books by the middle of December. If she starts a long novel, she may finish one more book by December~31. If she chooses two short books, she can reach 30. Equal credit gives her a reason to prefer the short books that it did not give her in June. The response thus rests on four conditions: every unit earns the same credit, units differ in size, the goal closes on a fixed date, and the user has a shortfall that can still be closed by that date. The platform itself pointed to this response in December 2016, when it recommended books under 200 pages to members who were behind on their pledges \citep{goodreads2016short}. The response also has boundaries. A reader who has already met the pledge has no reason to change, and a reader who is far behind cannot close the gap with a few short books. Readers set their pledges themselves and want to read the books they choose, so some will respond to a shortfall only by reading more. The prediction therefore concerns the average across readers and requires only that some readers have an attainable shortfall in December.

December reading also differs from other months for reasons unrelated to any goal, such as holiday titles and time off from work, and these differences were present before the challenge existed. We therefore compare December with the rest of the reader's own year, and the challenge years with the years before the challenge. We refer to the percentage by which the books a reader finishes in December are shorter than her other books in the same year as the \textit{December length gap}. If the year-end deadline leads some readers to choose shorter books, this gap should be larger once the challenge exists. Thus, we hypothesize:

\hyp{1a}{The December length gap for the books that readers finish is larger after the introduction of the Reading Challenge than before it.}

\subsection{The year-end deadline and the length of books readers start}
\label{sec:starts}

H1a concerns the books that enter the year's count, which are the books that readers finish in December. A larger December length gap among finished books is consistent with the choice of shorter books, but it can also arise in two other ways. A reader may hurry to finish a book that she had already begun and that happens to be short, while leaving a longer book for January. A reader may also update her shelf at the end of the year and assign December finish dates to short books that she read earlier. In both cases the books recorded as finished in December become shorter although the reader has not chosen differently. The argument in Section~\ref{sec:mechanism} is about the choice of the next book, so it should also hold at the moment that choice is made.

The start of a book is that moment. A reader who takes up a new book in December knows how many days remain in the year, and a book begun then counts toward the pledge only if it can be finished by December~31. The time needed to finish a book increases with its length, so a reader with an attainable shortfall has more reason to begin a short book in December than in other months. A reader with no pledge to meet has no such reason, and before the challenge existed the books begun in December should differ from a reader's other books only through seasonal reading. Evidence from interviews is consistent with this reasoning. Some participants in online reading challenges said that they started thinner or easier books to stay on track \citep{dera2024embarking}. If the year-end deadline changes the choice of books, the December length gap should therefore become larger for the books that readers start as well as for the books that they finish. Thus, we hypothesize:

\hyp{1b}{The December length gap for the books that readers start is larger after the introduction of the Reading Challenge than before it.}

\subsection{The moderating role of the time remaining}
\label{sec:timeleft}

H1a and H1b compare December with the rest of the year. The argument behind them implies more than a difference between months, because the pressure of the deadline is not constant within December. We refer to the increase in the December length gap after the introduction of the challenge as the \textit{additional shortening} of December books, and we expect it to grow as the deadline approaches for two reasons.

First, the set of books that a reader can still finish shrinks as the days pass. In early December, a reader with a shortfall of one book can still finish most books of ordinary length at her usual pace. With a week left, only shorter books can be completed in time, and in the last days of the month only a short book or a book that is nearly finished can. For a reader who is still short of the pledge and can still reach it, the books that can close the gap therefore become shorter as the remaining time declines. Research on time limits in online settings likewise shows that a short remaining window changes what people choose. Offers limited to a short period create time pressure and raise impulse purchases \citep{liang2023online}, and in gamified online learning the length of the time window changes when learners give up \citep{gao2025clocking}.

Second, the motivation to reach a goal tends to rise as the end of goal pursuit comes closer. Effort increases with proximity to a goal \citep{hull1932goal,kivetz2006goal}, and motivation is higher near the end of goal pursuit than in the middle \citep{bonezzi2011stuck}. Members of online communities contribute more in the days before they reach a rank or earn a badge \citep{goes2016incentive,vonrechenberg2016goals}. A reader who is one or two books short in the last week of the year is close to the pledge in units and close to the deadline in time. She has a strong reason to finish one more book and little time in which to do it. Both conditions favor the shorter book, and both are strongest at the very end of the year. The additional shortening should therefore be larger for books finished in the last days of December than for books finished earlier in the month. Thus, we hypothesize:

\hyp{2}{The less time remains before December~31, the larger the additional shortening of the books that readers finish.}

%% file: sections/03_data.tex
\section{Research design}
\label{sec:researchdesign}

\subsection{Data}
\label{sec:data}

We test our hypotheses using data from Goodreads, a large platform on which members keep online shelves of books they plan to read, are reading, or have finished. Members can enter start and finish dates for a book, write a review, and share their activity with other readers \citep{thelwall2017goodreads}. On January~10, 2011, Goodreads announced a Reading Challenge open to all members \citep{goodreads2011challenge}. A member chooses how many books to finish by December~31. Each finished book advances the count by one, and members can share the progress display with friends or embed it on a website. Goodreads reported that 154,169 members pledged more than ten million books in the first year, and that 303,232 members pledged an average of 58 books in 2012 \citep{goodreads2013join}.

Goodreads provides a suitable empirical setting for our study for three reasons. First, the count goal has the features that our argument requires. Every book earns the same credit, books differ widely in length, and the goal closes on a fixed date. Second, members recorded the books they finished for several years before the challenge existed, so the records show year-end reading with and without the feature. Before 2011, some members organized their own challenges in discussion groups, but the platform offered no pledge and no progress display. Third, each record links a reader, a book, and a finish date, which allows us to compare the books that the same reader finished at different times of the same year.

We use the UCSD Book Graph, which draws on public Goodreads shelves collected in late 2017. Its anonymized reader identifiers link a member's records across years \citep{wan2018item,wan2019fine}. Of its \NShelf shelf entries, \NRaw identify a book as read and give a finish date. We study 2008--2016 because few records precede 2008 and the crawl ended before the 2017 deadline. The sample period therefore covers three Decembers before the launch and six after it. We count a work once per reader and retain the earliest finish when a reader recorded several editions, so that several editions of the same work are not counted as several books. We refer to each dated reader--work record as a \textit{completion}. The resulting sample contains \NFinishes completions from \NReaders readers across \NReaderYears reader-years. Table~\ref{tab:flow} reports the construction of the sample.

Before estimation, we apply two filters that are unrelated to our hypotheses. First, the book-length analyses require a measured length, which is available for \ShareBooksLen\% of the \NBooksMeta books in the catalog. Second, recorded finish dates cluster on the first of each month, which is consistent with some readers specifying only the month. The day of the finish is therefore uncertain for these records, and we exclude them from the book-length regressions. These filters leave \NFinishesLen completions. We keep first-of-month records when counting a reader's distinct works for the full year.

Our identification strategy relies on within-reader-year variation. We compare the books that a reader finished in December with the books that the same reader finished in the rest of the same year, and we ask how this difference changed after the challenge was introduced. Goodreads introduced the feature site-wide on a single date, so, as in studies that use changes in the availability of gamified features \citep{moldon2021gamification,blanchard2025game}, the design compares periods with different platform rules. Members choose whether to take part in a gamified feature and may do so for reasons related to their behavior \citep{chapkovski2026trading}. The shelves identify the books a member logged but omit challenge enrollment and pledge amounts. We therefore cannot compare participants with non-participants, and our estimates describe the change across all readers who recorded books, including those who did not join the challenge. Attributing the change to the challenge requires that December's relative book length would otherwise have remained near its pre-launch level. Goodreads also began directing members' attention to their year-end records in later years. In December 2013, its \textit{Year in Books} announcement invited members to add missing finish dates \citep{goodreads2013yearinbooks}, and from December 2016 the site recommended short books to readers hoping to reach their targets \citep{goodreads2016short,goodreads2018short,goodreads2023short}. We report estimates for the years that precede these messages in Section~\ref{sec:robust}.

\subsection{Variables}
\label{sec:measures}

\textbf{Book length:} Book length captures the size of the counted unit, which is the quantity that equal credit ignores. We measure it in pages. Editions of the same work can differ in pagination, so we take the median page count across the print and electronic editions of a work that have 20 to 2,000 pages. We prefer this measure to the page count of the recorded edition because a reader's choice of edition would otherwise change the measured length of the same text. When the work-level measure is unavailable, we use the recorded edition's page count if it falls in the same range, and we report results with edition page counts as a robustness check. A recorded audiobook receives the page length of its corresponding text when available. The median completion with a measured length is \MedianPages pages. We use the logarithm of pages in the regressions, so that coefficients describe proportional differences in length.

\textbf{December and time remaining:} The deadline is common to all members, so we measure the time remaining by the date of the finish. An indicator marks completions dated in December. To capture the time remaining before the deadline, we divide the month into December~2--25, December~26--30, and December~31. A finer division covers November and December in seven intervals for finish dates and in six for start dates. To compare the annual deadline with dates on which no pledge closes, we also mark the last three days of each month from January through November and the first days of January.

\textbf{Challenge period:} The challenge was available to all members from January 2011. An indicator marks completions dated 2011--2016 and measures the availability of the feature.

\textbf{Start dates:} For some records, the shelf entry gives the date on which the reader started the book. We use the start date to test H1b, because it places a book in the month in which the reader took it up. Start dates became more common over the sample period. They are recorded for \ShareTrackedPre\% of completions in 2008--2010 and for \ShareTrackedPost\% in 2011--2016.

\textbf{Recording dates:} The shelf entry also gives the date a book was added and the date of the last update. We use these fields to assess whether the results reflect when books were recorded instead of when they were read. Recording became more timely over the sample period. In 2008--2010, readers added \ShareBackfillPre\% of completed books more than 30 days after the stated finish, compared with \ShareBackfillPost\% in 2011--2016, and the share of first-of-month finish dates fell from \ShareDayOnePre\% to \ShareDayOnePost\%.

\textbf{Completions and completed-book pages:} A post hoc analysis compares the number of books finished with the pages those books contain. For each period, we calculate the number of completions with a measured length per calendar day and the sum of the pages in those completions per calendar day. A book's pages are assigned to the day of its recorded finish, including any pages read earlier, because the shelves do not record daily reading. We drop the first day of each month when calculating these daily rates.

Members' shelf names also identify forms and genres, such as novellas, comics, and holiday titles, which we use in robustness checks and post hoc analyses (Appendix~\ref{app:vars}). Table~\ref{tab:summary} reports descriptive statistics for the two periods.

\begin{table}[htbp]
\centering
\caption{Sample construction}
\label{tab:flow}
\small
\input{tables/tab_flow}
\end{table}

\begin{table}[htbp]
\centering
\caption{Sample description}
\label{tab:summary}
\small
\input{tables/tab_summary}
\par\medskip
\begin{minipage}{0.92\textwidth}\footnotesize
\textit{Notes.} Completions with a finish date between 2008 and 2016, one record per reader and work. Length is the median page count over a work's print and e-book editions. ``Added $>$30 days after the finish'' compares the date a book was added to the member's shelves with its recorded finish date. ``Last updated within a week'' compares the date the record was last updated with the finish date.
\end{minipage}
\end{table}

%% file: tables/tab_flow.tex
\begin{tabular}{lr}
\toprule
Step & Records \\
\midrule
Member--book shelf records, all statuses & 228,648,342 \\
Marked as read with a recorded finish date & 47,111,047 \\
Finished 2008--2016, one record per reader and work & 37,780,672 \\
\quad with a book length & 35,813,670 \\
\quad with a length and a finish date not on the 1st of a month (length sample) & 31,682,484 \\
\midrule
Readers, 2008--2016 & 610,464 \\
Reader-years, 2008--2016 & 1,954,231 \\
\bottomrule
\end{tabular}

%% file: tables/tab_summary.tex
\begin{tabular}{lrrr}
\toprule
 & 2008--2010 & 2011--2016 & All \\
\midrule
Completions (dated) & 2,750,097 & 35,030,575 & 37,780,672 \\
Readers & 136,222 & 593,549 & 610,464 \\
Reader-years & 246,715 & 1,707,516 & 1,954,231 \\
Length sample (with a length, not dated on the 1st) & 1,853,321 & 29,829,163 & 31,682,484 \\
Median completions per reader-year & 3 & 7 & 6 \\
Mean completions per reader-year & 11.1 & 20.5 & 19.3 \\
Median length (pages) & 334 & 326 & 326 \\
Share finished in December (\%) & 8.3 & 8.7 & 8.6 \\
Share dated on the 1st of a month (\%) & 30.2 & 10.0 & 11.5 \\
Share added $>$30 days after the finish (\%) & 34.5 & 7.8 & 9.7 \\
Share last updated within a week of the finish (\%) & 43.7 & 68.6 & 66.8 \\
Share on a date with 3+ completions by the reader (\%) & 24.7 & 16.5 & 17.1 \\
Share with a start date (\%) & 23.4 & 69.5 & 66.2 \\
Median days from start to finish & 5 & 4 & 4 \\
Share rated (\%) & 93.4 & 92.2 & 92.3 \\
Mean rating (1--5) & 3.73 & 3.87 & 3.86 \\
\bottomrule
\end{tabular}

%% file: sections/04_approach.tex
\subsection{Models}
\label{sec:approach}

\subsubsection{Baseline model}

We estimate the relationship between the year-end deadline and book length using a within-reader-year specification. For work $b$ finished by reader $i$ in year $t$, let $\ell_{ibt}$ denote log page count and $\mathit{Dec}_{ibt}$ indicate a December finish. We first estimate a separate December gap for each year,
\begin{equation}
\ell_{ibt} = \alpha_{it} + \beta_t \, \mathit{Dec}_{ibt} + \varepsilon_{ibt},
\label{eq:year}
\end{equation}
where $\alpha_{it}$ is a reader-year fixed effect. The fixed effect absorbs differences in taste, reading speed, and recording habits across readers and across a reader's years, so that $\beta_t$ gives the within-reader-year difference in mean log length between December and the rest of the year. To compare the gap before and after the launch, we pool the years,
\begin{equation}
\ell_{ibt} = \alpha_{it} + \beta \, \mathit{Dec}_{ibt} + \delta \, \mathit{Dec}_{ibt} \times \mathit{Post}_{t} + \varepsilon_{ibt},
\label{eq:did}
\end{equation}
where $\mathit{Post}_t$ marks 2011--2016. The coefficient $\beta$ gives the pre-launch December length gap. The coefficient $\delta$ gives the additional shortening after the launch and tests H1a, which predicts $\delta<0$. Any change shared equally by all months of a reader's year is absorbed by the fixed effect, so the model does not identify a response to the count that is constant over the year.

A reader-year contributes to this comparison when the reader has completions in both parts of the year. If $n_D$ books were finished in December and $n_O$ in January--November, the regression weights that reader-year's length difference in proportion to $n_D n_O/(n_D+n_O)$. The coefficient $\delta$ therefore describes the average December book, and reader-years with many completions in both parts of the year receive more weight. We also report estimates that give each contributing reader-year equal weight and estimates that weight reader-years by their January--November completions alone, a number that December reading cannot change. We report coefficients multiplied by 100 and cluster standard errors by reader. A coefficient $\delta$ corresponds to $100\delta$ log points, or $100[\exp(\delta)-1]$ percent.

To test H1b, we estimate Equation~\eqref{eq:did} on books grouped by their recorded start date. The December indicator then marks books started in December, and the reader-year is defined by the start date. The sample contains books started in 2008--2015 on a day other than the first of a month and recorded as finished within 365 days. The shelves were collected in late 2017, so ending with starts in 2015 gives every book in the sample a full year in which its finish could be recorded. A book started in December 2016 would appear only if it was finished within about ten months. H1b predicts $\delta<0$ in this sample as well.

\subsubsection{Time-remaining model}

To test H2, we replace the December terms in Equation~\eqref{eq:did} with indicators for three intervals of the month,
\begin{equation}
\ell_{ibt} = \alpha_{it} + \sum_{k=1}^{3} \beta_k \, D^{k}_{ibt} + \sum_{k=1}^{3} \delta_k \, D^{k}_{ibt} \times \mathit{Post}_{t} + \varepsilon_{ibt},
\label{eq:bins}
\end{equation}
where $D^{1}$, $D^{2}$, and $D^{3}$ mark finishes on December~2--25, December~26--30, and December~31. January--November completions remain the reference. Each $\delta_k$ gives the additional shortening in one interval. H2 predicts that the additional shortening is larger in the later intervals, that is, $\delta_3<\delta_2<\delta_1$. We test the difference between each later interval and December~2--25.

To trace the change in finer steps and over a longer horizon, we also estimate Equation~\eqref{eq:bins} with seven intervals that run from November~2 to December~31 and with January--October completions as the reference. For the dates on which books were started, we use six intervals, with December~26--31 as the last. We repeat the finer model with equal weight for each reader-year and in samples that exclude dates on which a reader recorded three or more completions. We also estimate, for each year, the difference between books finished on December~26--31 and books finished earlier in the month.

\subsubsection{Falsification tests}
\label{sec:falsmodel}

The argument also implies where the additional shortening should not appear, which provides two falsification tests. First, the pledge is settled only on December~31. The end of an ordinary month carries no consequence for the count, so no additional shortening should appear there. If readers had instead become more likely to finish or record short books at the end of any period, a similar change would appear in the last days of every month. We add indicators for the last three days of each month from January through November, together with indicators for December~29--31 and for the other days of December, each interacted with the challenge period. The other days of January--November form the reference, and we compare the change at ordinary month ends with the change for December~29--31.

Second, once the deadline has passed, the counter begins again from zero and a full year remains to meet a new pledge. The new year is also a temporal landmark that marks a fresh start \citep{dai2014fresh}. The additional shortening should therefore recede in early January. We compare books finished on January~2--10 with the rest of the reader's year, before and after the first challenge December. For this comparison the challenge period begins in 2012, because January 2012 is the first January that follows a challenge December. We also place the January and late-December indicators in one regression and test whether the two changes are equal. We treat these two predictions as tests of the interpretation and not as hypotheses, because they concern the absence of a change.

\subsubsection{Post hoc analysis of completions and pages}
\label{sec:posthocmodel}

To examine what the change in book length implies for the count that the platform observes, we calculate daily rates of completions and of completed-book pages for December and for October--November across the readers in the sample. We define the \textit{December premium} as the percentage by which the December rate exceeds the October--November rate, and we calculate it separately for completions and for pages in 2008--2010 and in 2011--2016. If shorter books contribute to the year-end count, the premium in completions increases more than the premium in pages. Because total pages equal the number of completions multiplied by their mean length, the increase in the log completion ratio can be divided into a part due to lower mean length and a part due to more completed-book pages. We obtain standard errors from 200 Poisson bootstrap replications that resample readers with all their years.

The baseline months differ from those in the length regressions. The length regressions compare books within a reader's year, so any other month can be the reference. A daily rate also depends on how many readers are recording books, and that number moved differently within the year over the sample period. The daily number of recorded completions more than doubled between January and November of 2008, and from 2013 on it was lower in November than in January. We therefore compare December with October--November, the two months that immediately precede it. The ratio of the December rate to the October--November rate equals the Poisson pseudo-maximum-likelihood estimate of a December effect with reader-year fixed effects. Each premium therefore compares December with October--November within reader-years and gives more weight to reader-years with more completions. The premiums can still differ between the periods if the mix of readers changes or if more readers record books only in December. We therefore repeat the calculation for readers who were active before the launch, for readers with at least 20 completions in both periods, for other baseline months, and with equal weight for each reader-year (Appendix~\ref{app:results}).

%% file: sections/05_results.tex
\section{Results}
\label{sec:results}

\begin{figure}[htbp]
\centering
\includegraphics[width=0.82\textwidth]{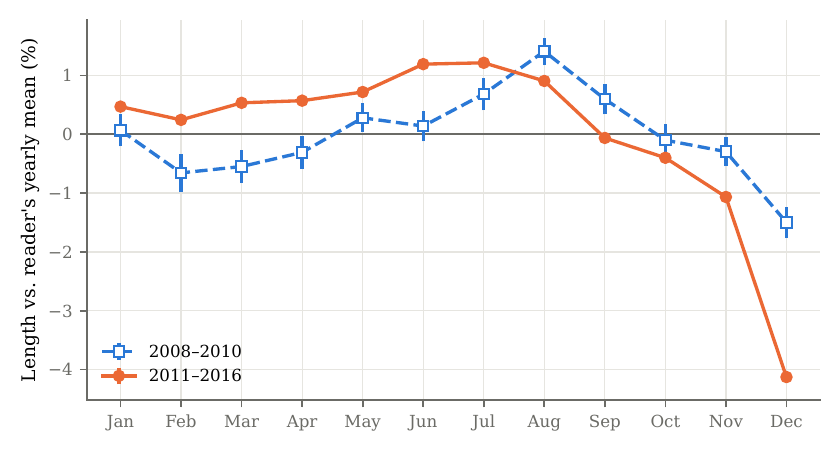}
\caption{Completion length by month, before and during the challenge years}
\label{fig:months}
\par\medskip
\begin{minipage}{0.82\textwidth}\footnotesize
\textit{Notes.} For each completion, log length minus the mean log length of the reader's completions that year, averaged by month of finishing and shown as a percentage. Bars are 95\% confidence intervals clustered by reader.
\end{minipage}
\end{figure}

\begin{figure}[htbp]
\centering
\includegraphics[width=0.82\textwidth]{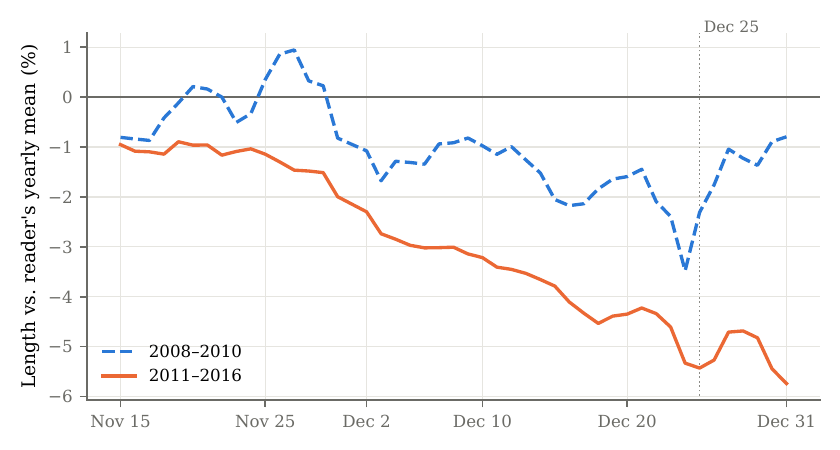}
\caption{Completion length by day of finishing, November 15 to December 31}
\label{fig:days}
\par\medskip
\begin{minipage}{0.82\textwidth}\footnotesize
\textit{Notes.} Log length minus the reader-year mean, averaged by day of finishing and smoothed with a centered three-day average weighted by the number of completions. December~1 is excluded with all first-of-month dates.
\end{minipage}
\end{figure}

Before turning to regression results, we present model-free evidence on the patterns underlying our hypotheses. Figure~\ref{fig:months} plots the length of completed books by month of finishing, relative to the mean length of the reader's books in that year, separately for 2008--2010 and 2011--2016. Figure~\ref{fig:days} plots the same measure by day of finishing from November~15 to December~31.

Two patterns are visible. First, December stands out from the rest of the calendar after the launch (Figure~\ref{fig:months}). Relative to the mean log length of a reader's books that year, December fell by \MonthChangeDec log points between the two periods, November by \MonthChangeNov, and changes from January through October ranged from \MonthChangeMin to \MonthChangeMax. All twelve months share the same annual benchmark, so shorter December books raise the relative position of other months slightly. Second, the weeks around Christmas looked different before and after the launch. Before 2011, relative book length dipped before Christmas and recovered in the last week of the year. During the challenge years it began falling in late November and reached its lowest level on December~31 (Figure~\ref{fig:days}). These patterns motivate the within-reader regression analyses that follow.

\subsection{The year-end deadline and books finished}
\label{sec:main}

\begin{figure}[htbp]
\centering
\includegraphics[width=0.82\textwidth]{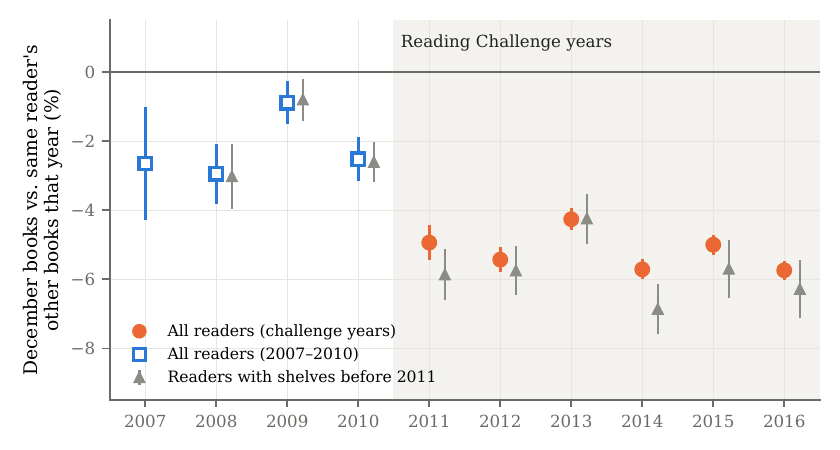}
\caption{December completions compared with the same reader's other completions that year}
\label{fig:year}
\par\medskip
\begin{minipage}{0.82\textwidth}\footnotesize
\textit{Notes.} Each point is $\beta_t$ from Equation~\eqref{eq:year}, a regression of log book length on a December indicator with reader-year fixed effects, estimated separately for each year and shown as a percentage. Bars are 95\% confidence intervals clustered by reader. The gray series restricts to readers with at least five completions dated 2009--2010 that were first added to their shelves before January 1, 2011. The main sample begins in 2008. The figure includes 2007 for context. Completions dated on the first of a month are excluded.
\end{minipage}
\end{figure}

Figure~\ref{fig:year} reports the December length gap for each year, estimated with Equation~\eqref{eq:year}. December books were shorter than a reader's other books even in the years before the challenge. From 2008 to 2010 they were \PreYearMin to \PreYearMax\% shorter than the same reader's other books that year (Figure~\ref{fig:year}). The gap reached \DecTwentyEleven\% in the first challenge year and remained between \PostYearMin and \PostYearMax\% through 2016. The site gained many members during this period. To see whether the change reached readers who were already on the platform, the gray series follows \NCohort readers whose shelves already contained at least five books with 2009--2010 finish dates by the end of 2010. Their December books followed a similar pattern.

The three pre-launch gaps differ from one another. With 2010 as the base year, a joint test rejects that the 2008 and 2009 gaps equal the 2010 gap ($\chi^2(2)=\PreTestChi$, $p<0.001$; Table~\ref{tab:timing}, panel~a). The 2009 gap (\GapYrNine\%) was smaller than the gaps in 2008 (\GapYrEight\%) and 2010 (\GapYrTen\%). These differences do not form a trend toward shorter December books. The 2007 gap, from the year before the sample begins, was \GapYrSeven\%. Relative to 2010, the gap was \EventMin to \EventMax log points larger in each challenge year, and the smallest challenge-year gap (2013) exceeded the largest pre-launch gap (2008) by \EventClosest log points (SE \EventClosestSE).

Table~\ref{tab:main} reports the estimates of Equation~\eqref{eq:did}. Across the three pre-launch years, December books were \DecPre\% shorter than the reader's January--November books. Across the six challenge years, they were \DecPost\% shorter (Table~\ref{tab:main}, column~1). The interaction indicates an additional shortening of \DiDlp log points (SE \DiDse), or about \DiD\%, for the average December book. This amounts to about \PagesShorter pages for a book the length of the sample median (\MedianPages pages). The comparison draws on \NContribPre reader-years before the launch and \NContribPost after it, and the regression gives more weight to reader-years with many completions in both parts of the year. When each reader-year counts equally, the additional shortening is \EqDiD log points (SE \EqDiDSE). It is \WJanNov log points (SE \WJanNovSE) when reader-years are weighted by their January--November completions alone (Table~\ref{tab:ident}). These estimates are averages over all readers who recorded books, including those who did not join the challenge and those who had already met their pledges. If the change is concentrated among readers with an attainable shortfall, as the argument in Section~\ref{sec:mechanism} implies, the change among those readers is larger than these averages. Section~\ref{sec:deadline} shows that the change was considerably larger near the deadline. Therefore, H1a is supported.

\begin{table}[htbp]
\centering
\caption{December completion length before and during the challenge years}
\label{tab:main}
\footnotesize
\setlength{\tabcolsep}{4pt}
\input{tables/tab_main}
\par\medskip
\begin{minipage}{0.95\textwidth}\footnotesize
\textit{Notes.} The dependent variable is log book length $\times 100$, with reader-year fixed effects. ``December'' is December's gap in 2008--2010. ``December $\times$ 2011--2016'' is its change in the challenge years (Equation~\ref{eq:did}). Standard errors clustered by reader in parentheses. (1) Completions with a measured length and a finish date other than the first day of a month. (2) Readers with at least 20 completions in 2008--2010 and in 2012--2016. (3) Readers with at least five completions dated 2009--2010 that were first added to their shelves before January 1, 2011. (4) Excludes books shelved as holiday or Christmas reading and books shelved as romance. (5) Books whose first edition appeared in 2009 or earlier. (6) Completions recorded on a print edition. (7) Length from the finished edition's own page count instead of the work median.
\end{minipage}
\end{table}

\subsection{The year-end deadline and books started}
\label{sec:startsresults}

We next place each book in the month in which the reader reported starting it. The sample contains books started in 2008--2015 and recorded as finished within 365 days, excluding first-of-month starts (Table~\ref{tab:appendix}, panel~b). Before the launch, books started in December were \StartPre\% shorter than the reader's other starts that year. The gap widened by a further \StartDiD\% in 2011--2015 (SE \StartDiDSE log points), or \StartStrictDiD\% (SE \StartStrictDiDSE log points) among promptly updated records with fewer than three completions on the same date. A change confined to the assignment of finish dates, or to hurrying through books that were already under way, would be hard to reconcile with this result. Among the \NStartBoth readers who recorded start dates in both periods, the gap widened by \StartBothPct\% (SE \StartBothSE log points). Readers also did not hold longer books over the deadline more often than before. Among books started in December, the association between a book's length and its being finished after December~31 became weaker after the launch, by \CarryLenChg percentage points per unit of log length (SE \CarryLenChgSE). Of the pre-launch December starts in the sample, \StartPreShareTen\% come from 2010, when start dates became common. Therefore, H1b is supported.

\subsection{The moderating role of the time remaining}
\label{sec:deadline}

Panel~(a) of Table~\ref{tab:appendix} reports the estimates of Equation~\eqref{eq:bins}, which compares three intervals of December with January--November. Before the launch, books finished on December~2--25, December~26--30, and December~31 were \BinEarlyPre, \BinLatePre, and \BinThirtyOnePre\% shorter, respectively. In the challenge years the corresponding gaps reached \BinEarlyPost, \BinLatePost, and \BinThirtyOnePost\%. The additional shortening was therefore \BinEarlyChg\% in the first interval, \BinLateChg\% in the second, and \BinThirtyOneChg\% on the last day. Compared with December~2--25, the shift toward shorter books was larger by \LateMinusEarly log points (SE \LateMinusEarlySE) on December~26--30 and by \ThirtyOneMinusEarly log points (SE \ThirtyOneMinusEarlySE) on December~31. The additional shortening on December~31 was about three times as large as in the first 25 days of the month. For a book of median length it corresponds to about \PagesThirtyOne pages.

\begin{figure}[htbp]
\centering
\includegraphics[width=0.95\textwidth]{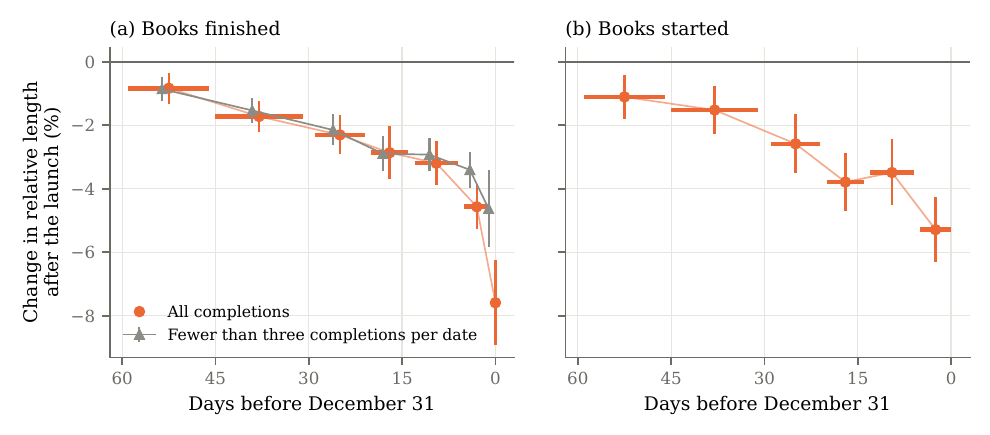}
\caption{Change in relative book length after the launch, by time remaining before December 31}
\label{fig:gradient}
\par\medskip
\begin{minipage}{0.95\textwidth}\footnotesize
\textit{Notes.} Each point is the coefficient on an interval indicator interacted with the challenge period, from a regression of log book length on the interval indicators and these interactions with reader-year fixed effects, shown as a percentage. January--October books are the reference. Horizontal segments mark the days that an interval covers. Vertical bars are 95\% confidence intervals clustered by reader. Panel~(a) groups books by finish date in seven intervals, and its gray series excludes dates on which a reader recorded three or more completions. Panel~(b) groups books by start date in six intervals, for books started in 2008--2015 and finished within 365 days. First-of-month dates are excluded. Table~\ref{tab:gradient} reports the estimates.
\end{minipage}
\end{figure}

Figure~\ref{fig:gradient} traces the change in finer steps and over a longer horizon. We divide the last two months of the year into seven intervals and compare each with the reader's January--October books (Table~\ref{tab:gradient}, column~1). After the launch, books finished on November~2--15 became \GradNovA\% shorter relative to those books. The change then grew in every interval, to \GradNovB\% on November~16--30, \GradDecA\% on December~2--10, \GradDecB\% on December~11--17, \GradDecC\% on December~18--25, \GradDecD\% on December~26--30, and \GradDecE\% on December~31. The books that readers started show the same overall pattern across six intervals, with one reversal in the middle of December (Figure~\ref{fig:gradient}, panel~b). The change was \SGradNovA\% for books started on November~2--15 and \SGradDecD\% for books started on December~26--31, and the last interval exceeded December~2--10 by \StartLastMinusFirst log points (SE \StartLastMinusFirstSE). Because November books also became shorter, the January--November reference in Equation~\eqref{eq:did} makes the estimate for H1a conservative.

The gradient holds under other weights and recording restrictions (Table~\ref{tab:gradient}, columns~2--4). With equal weight for each reader-year, the estimates are smaller and rise from zero in early November to \ThirtyOneEqual log points on December~31. Without dates on which a reader recorded three or more completions, and in the strict recording sample, the change in late December exceeds the change in early November by \LateVsNovMin log points or more. The last day carries the largest estimate in every column, and its size depends on dates with many completions. The step from December~26--30 to December~31 is \LastStep log points (SE \LastStepSE) in the full sample and \LastStepNoHigh log points (SE \LastStepNoHighSE) without those dates.

The contrast within December also changed sign. In each pre-launch year, books finished on December~26--31 were longer than books finished earlier in the month, by \LateEarlyPreMin to \LateEarlyPreMax log points. In each challenge year they were shorter, by \LateEarlyPostMin to \LateEarlyPostMax log points (Table~\ref{tab:timing}, panel~b). With each year given equal weight, the difference between the two periods is \LateEarlyChg log points (SE \LateEarlyChgSE). Therefore, H2 is supported.

\subsection{Falsification tests}
\label{sec:falsification}

The first falsification test asks whether the additional shortening appears at the end of an ordinary month, where no pledge closes (Table~\ref{tab:appendix}, panel~g). Across January--November, the length of books finished on the last three days relative to other days of those months changed by \MonthEndChg log points (SE \MonthEndChgSE). Against the same reference days, books finished on December~29--31 became \DecEndChg log points shorter (SE \DecEndChgSE). The two changes differ by \EndDiff log points (SE \EndDiffSE). The additional shortening is therefore specific to the annual deadline. Looking at each month separately, month-end changes ranged from \MonthEndMin to \MonthEndMax log points in January--October. Late November, when the daily series already begins to fall, showed a shift of \NovEndChg log points toward shorter books (SE \NovEndChgSE). The second test asks whether the additional shortening recedes once the deadline has passed (Table~\ref{tab:appendix}, panel~c). On January~2--10 following a challenge December, the change was \JanChange log points toward shorter books (SE \JanChangeSE), far smaller than the change in the last days of December. In a regression that includes the January and the late-December indicators together, the change for December~29--31 exceeded the change for January~2--10 by \JointDiff log points (SE \JointDiffSE; $\chi^2(1)=\JointChi$, $p<0.001$; Table~\ref{tab:timing}, panel~c). If readers had held many long books over from December, longer completions would have appeared just after the deadline, and the estimate gives no sign of this.

\subsection{Robustness checks}
\label{sec:robustall}

We conduct a series of robustness checks to assess whether our findings depend on who uses the platform, how books were recorded, which books are included, how length is measured, and where the break is placed. Table~\ref{tab:robust} summarizes the concern addressed by each check, the corresponding check, and the finding for the additional shortening of books finished in December, which is $-$\DiDlp log points in the baseline model. The two subsections that follow report the details.

\begin{table}[htbp]
\centering
\caption{Summary of robustness checks}
\label{tab:robust}
\footnotesize
\par\smallskip
\input{tables/tab_robust_summary}
\par\medskip
\begin{minipage}{0.97\textwidth}\footnotesize
\textit{Notes.} Each estimate is 100 times the coefficient on December $\times$ 2011--2016 from Equation~\eqref{eq:did} in the sample or specification named, with standard errors clustered by reader in parentheses. The placebo rows interact December with 2010 in the 2008--2010 sample and with 2014--2016 in the 2011--2016 sample. The last row reports the change in the mean reader-year gap under the weights named, with bootstrap standard errors. Details are in Tables~\ref{tab:main}, \ref{tab:recording}, and~\ref{tab:ident}.
\end{minipage}
\end{table}

Together, these checks support the main pattern. The additional shortening is not confined to new members, to records entered late, to the last days of the year, to seasonal titles, or to the years in which the platform sent year-end messages. Breaks placed in years without a launch show changes about a quarter as large, and the estimate is \EqDiD log points when each reader-year receives equal weight.

\subsubsection{Date quality and selective recording}
\label{sec:recording}

A year-end update to a shelf could give short books a December finish date even if they had been read earlier. The degree of shortening changes little when we restrict attention to entries with fewer opportunities for such revisions (Table~\ref{tab:recording}). Column~1 requires the last update to fall within a week after the reported finish. Column~2 requires a start date, and column~3 excludes dates on which a reader recorded three or more completions. Imposing all three restrictions gives an additional December shortening of \DiDStrict\% (SE \DiDStrictSE log points). Columns~4 and~5 omit December~31 and December~29--31, respectively. Across all six specifications the additional shortening ranges from \RecMin to \RecMax\%, so the pattern extends beyond the final few dates when readers might update a shelf in batches.

\begin{table}[htbp]
\centering
\caption{December completion length under restrictions on recording}
\label{tab:recording}
\footnotesize
\setlength{\tabcolsep}{4pt}
\input{tables/tab_recording}
\par\medskip
\begin{minipage}{0.95\textwidth}\footnotesize
\textit{Notes.} As Table~\ref{tab:main}. (1) Records whose last update falls within seven days after the recorded finish, with no later update before the crawl. (2) Completions with a start date no more than a year before the finish. (3) Excludes reported finish dates on which the same reader recorded three or more completions. (4) Excludes completions dated December~31. (5) Excludes completions dated December~29--31. (6) Records satisfying (1), (2) and (3).
\end{minipage}
\end{table}

The result for books grouped by start date, reported with H1b in Section~\ref{sec:startsresults}, points in the same direction. The baseline sample excludes completions dated on the first of a month. H1a needs only the month of the finish, and with these records included the additional shortening is \FirstKept log points (SE \FirstKeptSE). Day-of-week effects that differ between the two periods leave the estimate at \WeekdayDiD log points (SE \WeekdayDiDSE).

\subsubsection{Alternative break years, readers, and books}
\label{sec:robust}

The additional shortening preceded the 2013 year-end announcement. It was already \SplitEarly\% in 2011--2012 (SE \SplitEarlySE log points), close to the \SplitLate\% observed in 2013--2016 (Table~\ref{tab:ident}). Omitting one year at a time gives an additional shortening of \LooMin to \LooMax log points, and omitting 2016, the first year with a short-book recommendation, gives \LooSixteen log points. Some movement in the December gap also occurred away from the launch year. Placing a break in 2010 within the pre-launch period gives a change of \PlaceboTen log points (SE \PlaceboTenSE). Placing it in 2014 within the challenge years gives \PlaceboFourteen log points (SE \PlaceboFourteenSE). Both are about a quarter of the launch-period estimate.

\begin{table}[htbp]
\centering
\caption{Checks on the timing of the change}
\label{tab:ident}
\footnotesize
\input{tables/tab_ident}
\par\medskip
\begin{minipage}{0.9\textwidth}\footnotesize
\textit{Notes.} Rows 1--6 report 100 times the interaction coefficient from Equation~\eqref{eq:did}, with standard errors clustered by reader. Rows 1--2 come from one regression with separate interactions for 2011--2012 and 2013--2016. Placebo rows move the break to 2010 or 2014 within one period. The reader-by-month specification absorbs reader-year and reader-by-calendar-month fixed effects by alternating projections, run for \ConvIter iterations. The largest group mean left at that point is below \ConvMax. The last three rows average each reader-year's December gap (mean log length of December completions minus that of other completions) under the weights named and compare 2011--2016 with 2008--2010. Their standard errors come from 200 reader-level Poisson bootstrap replications.
\end{minipage}
\end{table}

Readers also differed in how seasonal their reading had been. For the \NRMFE readers observed in both periods, allowing each reader a separate calendar-month pattern reduces the estimated additional shortening from \RMFEsame\% to \RMFE\%. Across columns~2--7 of Table~\ref{tab:main}, the estimated shortening ranges from \MainMin to \MainMax\%. Among the \NSameReaders readers with at least 20 completions in both 2008--2010 and 2012--2016, the December gap grew from \PreSame\% to \PostSame\%. Leaving 2011 out of the selection window keeps launch-year activity from determining who qualifies. The readers who were active before the launch (Figure~\ref{fig:year}) show an additional shortening of \DiDCohort\%. Grouping readers by the number of books they finished the previous year gives an additional shortening of \DiDLight, \DiDMedium, and \DiDHeavy\% for light, moderate, and heavy readers, respectively (Table~\ref{tab:appendix}). Weighting reader-year gaps by previous-year completions, in place of the regression weights, gives \WPrevYear log points (SE \WPrevYearSE).

Removing holiday titles and romance eliminates much of the December gap that existed before the challenge. The pre-launch gap falls to \PreNoHol\%, but the additional shortening after the launch remains \DiDNoHol\%. Books first published by 2009 show a shift of \DiDOld\%, and print editions show a shift of \DiDPrint\%. Using the recorded edition's page count in place of the median across editions gives \DiDEd\%. Electronic editions are a less conclusive case. They already had a \PreEbook\% December gap before 2011, and the estimated change in this smaller sample is imprecise (\EbookDiD log points toward longer books, SE \EbookDiDSE).

\subsection{Post hoc analyses}
\label{sec:posthoc}

The hypotheses concern which books readers choose. We conduct three post hoc analyses to examine what this change implies for the count that the platform observes, which books account for it, and whether readers attended to the count.

\subsubsection{Completed books and the pages they contain}
\label{sec:subst}

If readers respond to the deadline only with more effort and persistence, they finish more books of their usual length, and the number of completed books and the pages in those books rise in the same proportion. If some readers also choose shorter books, each additional completion contains fewer pages, and the count rises more than the pages. A platform that evaluates the challenge by the number of books completed near the deadline would attribute the whole increase to more reading. We therefore compare the two measures.

December was a busy month for Goodreads readers even before the challenge. In 2008--2010, the daily number of books recorded as finished was \SurgeBooksPre\% higher in December than in October--November. In 2011--2016, the difference reached \SurgeBooksPost\%, an increase of \SurgeBooksChg percentage points calculated from the unrounded rates (SE \SurgeBooksChgSE). Finish dates thus became more concentrated in December (Table~\ref{tab:counts}).

\begin{table}[htbp]
\centering
\caption{Book counts and completed-book pages in December relative to October--November}
\label{tab:counts}
\footnotesize
\setlength{\tabcolsep}{4pt}
\input{tables/tab_counts}
\par\medskip
\begin{minipage}{0.92\textwidth}\footnotesize
\textit{Notes.} Rates use completions and completed-book pages per retained calendar day. The first day of each month is excluded. For each period, the premium is the percentage by which December's daily rate exceeds the October--November rate. Changes are calculated before rounding. The share attributable to smaller books divides the decline in the log December-to-October--November mean length ratio by the increase in the corresponding log daily completion-rate ratio. Parentheses contain standard errors from 200 Poisson bootstrap replications that resample readers with all of their years.
\end{minipage}
\end{table}

A novella and a long biography each add one book to the December count. Adding up their pages gives a second measure of what readers finished. Before the challenge, December's completed books contained \SurgePagesPre\% more pages per day than books finished in October--November. During the challenge years the page premium rose to \SurgePagesPost\%, an increase of \SurgePagesChg percentage points (SE \SurgePagesChgSE). Completions thus increased on both measures, with a larger gain in books than in pages. The difference between the count premium and the page premium widened from \SurgeGapPre to \SurgeGapPost percentage points, a change of \SurgeChange points (SE \SurgeChangeSE). The count therefore rose more than the pages.

Total pages equal the number of completed books multiplied by their mean length. This identity lets us divide the additional December rise in the aggregate log daily count, relative to October--November, into the share due to a lower mean length and the share due to more completed-book pages. The decline in December's relative mean length accounts for \SizeShare\% of that rise (bootstrap SE \SizeShareSE percentage points, 95\% interval \SizeShareLo to \SizeShareHi\%). The increase in completed-book pages accounts for the remaining \EffortShare\%. These are pages in books assigned to their month of finish. A novel started in November and finished in December contributes all its pages to December, however many the reader had already read.

The widening of the difference between the two premiums holds across samples, baselines and weights (Table~\ref{tab:countsrobust}). Among the \NCohort readers who were active before the launch, the completion premium rose by \CohBooksChg points (SE \CohBooksChgSE) and the page premium by \CohPagesChg points (SE \CohPagesChgSE), so the difference widened by \CohGapChg points (SE \CohGapChgSE). Among readers with at least 20 completions in both periods, it widened by \SameGapChg points (SE \SameGapChgSE). With September--November, November, or October as the baseline, the widening ranges from \AltGapMin to \AltGapMax points. We also give each reader-year equal weight and calculate December's share of the reader's October--December completions and of their pages. The difference between the two shares widened by \EqShareWedge points (SE \EqShareWedgeSE) for all readers and by \EqCohWedge points (SE \EqCohWedgeSE) for readers who were active before the launch. The premiums themselves are less uniform than their difference. With equal weights, December's share of completions rose by \EqShareBooksChg points (SE \EqShareBooksChgSE) for all readers and did not change for readers who were active before the launch. The \SizeShare\% therefore describes the platform's aggregate records against the October--November baseline.

\subsubsection{Short books and short forms}
\label{sec:forms}

We next ask which books account for the change in mean length. Books under 200 pages accounted for a growing share of December completions relative to the rest of the year. Before the launch, these books made up \UnderDecPre\% of December completions and \UnderOthPre\% of completions in other months. Afterward the shares were \UnderDecPost\% and \UnderOthPost\% (Table~\ref{tab:composition}). Within reader-years, the December share of short books rose by an additional \UnderChg percentage points (SE \UnderChgSE). Graphic novels and comics gained \GraphicChg points (SE \GraphicChgSE), novellas and short stories gained \ShortChg (SE \ShortChgSE), and children's books gained \ChildChg (SE \ChildChgSE). Seasonal titles contributed less to the change. The December share of holiday titles rose by an additional \HolidayChg points (SE \HolidayChgSE), and romance lost \RomanceLoss points (SE \RomanceChgSE).

\begin{table}[htbp]
\centering
\caption{What readers finish in December}
\label{tab:composition}
\footnotesize
\setlength{\tabcolsep}{4pt}
\input{tables/tab_composition}
\par\medskip
\begin{minipage}{0.95\textwidth}\footnotesize
\textit{Notes.} Shares of completions with a length, by month of finishing. Categories other than length come from the shelves on which members most often place a book and can overlap. The last two columns are coefficients (percentage points) from regressions of the category indicator ($\times 100$) on December and December $\times$ 2011--2016 with reader-year fixed effects. Parentheses contain standard errors clustered by reader.
\end{minipage}
\end{table}

\subsubsection{Round annual totals and ratings}
\label{sec:roundratings}

Two further patterns bear on the interpretation. First, readers rated their December books essentially the same as their other books. The December difference in ratings was \RatingDec stars on a five-star scale during the challenge years (Table~\ref{tab:appendix}, panel~f).

Second, readers' annual totals provide another sign that some attended to the count. Compared with neighboring totals, the excess at multiples of ten rose from \BunchPre\% before the launch to \BunchPost\% afterward (Appendix~\ref{app:bunch}). Finishing a shorter book, reading more, and stopping upon reaching a target can all produce a round total.

%% file: tables/tab_main.tex
\begin{tabular}{lccccccc}
\toprule
 & (1) & (2) & (3) & (4) & (5) & (6) & (7) \\
 & \makecell{All} & \makecell{Same\\readers} & \makecell{Pre-2011\\cohort} & \makecell{No holiday,\\no romance} & \makecell{First pub.\\$\le$2009} & \makecell{Print\\editions} & \makecell{Edition\\pages} \\
\midrule
December & $-$2.11 & $-$2.66 & $-$2.12 & $-$0.56 & $-$2.16 & $-$1.44 & $-$2.13 \\
 & (0.19) & (0.23) & (0.19) & (0.24) & (0.20) & (0.21) & (0.20) \\
December $\times$ 2011--2016 & $-$3.29 & $-$3.32 & $-$3.83 & $-$3.62 & $-$3.49 & $-$2.94 & $-$2.96 \\
 & (0.20) & (0.30) & (0.26) & (0.25) & (0.21) & (0.22) & (0.21) \\
\midrule
Completions & 31.7M & 5.7M & 6.9M & 17.4M & 13.2M & 22.2M & 29.3M \\
Readers & 591,399 & 16,811 & 40,257 & 533,421 & 516,441 & 562,625 & 585,940 \\
\bottomrule
\end{tabular}

%% file: tables/tab_robust_summary.tex
\begin{tabularx}{\textwidth}{@{}>{\raggedright\arraybackslash}p{3.6cm}>{\raggedright\arraybackslash}X>{\raggedright\arraybackslash}p{4.3cm}@{}}
\toprule
Concern & Robustness check & Estimate (SE) \\
\midrule
New members with different year-end reading & Readers active before the launch; readers with at least 20 completions in both periods & $-$3.83 (0.26); $-$3.32 (0.30) \\
\addlinespace[3pt]
Reader-specific seasonal reading & Reader-by-calendar-month fixed effects, readers observed in both periods & $-$2.66 (0.26), compared with $-$3.66 (0.23) in the same sample \\
\addlinespace[3pt]
Late or batch entry of finish dates & Records last updated within a week of the finish; start date recorded; fewer than three completions per date; all three restrictions & $-$3.19 (0.24); $-$3.79 (0.29); $-$2.78 (0.16); $-$3.15 (0.29) \\
\addlinespace[3pt]
Dates heaped on the last days of the year & Excluding December~31; excluding December~29--31 & $-$3.10 (0.20); $-$2.96 (0.21) \\
\addlinespace[3pt]
Holiday and seasonal titles & Excluding books shelved as holiday reading or romance & $-$3.62 (0.25) \\
\addlinespace[3pt]
New short releases and new formats & Books first published by 2009; print editions & $-$3.49 (0.21); $-$2.94 (0.22) \\
\addlinespace[3pt]
Measurement of book length & Page count of the recorded edition & $-$2.96 (0.21) \\
\addlinespace[3pt]
Year-end messages from the platform & December $\times$ 2011--2012; omitting 2016 & $-$3.28 (0.24); $-$3.11 (0.20) \\
\addlinespace[3pt]
Timing of the break & Placebo breaks in 2010 and in 2014 & $-$0.90 (0.39); $-$0.73 (0.13) \\
\addlinespace[3pt]
Month-only finish dates & Keeping completions dated on the first of a month & $-$3.40 (0.18) \\
\addlinespace[3pt]
Day of the week of the finish & Day-of-week effects, separate for each period & $-$3.31 (0.20) \\
\addlinespace[3pt]
Weight on readers who finish many books & Equal weight for each reader-year; reader-years weighted by January--November completions & $-$1.60 (0.19); $-$1.90 (0.24) \\
\bottomrule
\end{tabularx}

%% file: tables/tab_recording.tex
\begin{tabular}{lcccccc}
\toprule
 & (1) & (2) & (3) & (4) & (5) & (6) \\
 & \makecell{Last updated\\within a week} & \makecell{Start date\\recorded} & \makecell{Fewer than 3\\per date} & \makecell{Without\\Dec.~31} & \makecell{Without\\Dec.~29--31} & \makecell{Strict\\(1)+(2)+(3)} \\
\midrule
December & $-$1.92 & $-$1.59 & $-$1.71 & $-$2.20 & $-$2.24 & $-$1.02 \\
 & (0.23) & (0.28) & (0.15) & (0.19) & (0.20) & (0.28) \\
December $\times$ 2011--2016 & $-$3.19 & $-$3.79 & $-$2.78 & $-$3.10 & $-$2.96 & $-$3.15 \\
 & (0.24) & (0.29) & (0.16) & (0.20) & (0.21) & (0.29) \\
\midrule
Completions & 23.0M & 22.9M & 28.1M & 31.5M & 31.3M & 16.0M \\
Readers & 561,694 & 542,050 & 589,323 & 590,941 & 589,965 & 516,568 \\
\bottomrule
\end{tabular}

%% file: tables/tab_ident.tex
\begin{tabular}{lcc}
\toprule
 & Estimate & SE \\
\midrule
December $\times$ 2011--2012 & $-$3.28 & (0.24) \\
December $\times$ 2013--2016 & $-$3.29 & (0.20) \\
Placebo break in 2010 (2008--2010 only) & $-$0.90 & (0.39) \\
Placebo break in 2014 (2011--2016 only) & $-$0.73 & (0.13) \\
Reader-by-calendar-month fixed effects (readers in both periods) & $-$2.66 & (0.26) \\
\quad Same sample, reader-year fixed effects only & $-$3.66 & (0.23) \\
Leave one year out: range of December $\times$ 2011--2016 & \multicolumn{2}{c}{$-$3.74 to $-$2.72} \\
Reader-year gaps, change between the periods: & & \\
\quad Equal weight for each reader-year & $-$1.60 & (0.19) \\
\quad Weighted by January--November completions & $-$1.90 & (0.24) \\
\quad Weighted by previous-year completions & $-$1.98 & (0.29) \\
\bottomrule
\end{tabular}

%% file: tables/tab_counts.tex
\begin{tabular}{lccc}
\toprule
 & 2008--2010 & 2011--2016 & Change \\
\midrule
\multicolumn{4}{l}{\textit{December daily rate relative to October--November (\%)}} \\
\quad Completions & 8.5 (0.6) & 12.3 (0.2) & 3.9 (0.6) \\
\quad Pages in completed books & 7.7 (0.6) & 9.8 (0.2) & 2.1 (0.7) \\
\quad Difference (completions $-$ pages) & 0.8 (0.2) & 2.5 (0.1) & 1.7 (0.2) \\
\quad Share of the additional rise in completions from smaller books (\%) & & & 44 (10) \\
\bottomrule
\end{tabular}

%% file: tables/tab_composition.tex
\begin{tabular}{lrrrrcc}
\toprule
 & \multicolumn{2}{c}{2008--2010} & \multicolumn{2}{c}{2011--2016} & \multicolumn{2}{c}{Within reader-year (pp)} \\
\cmidrule(lr){2-3}\cmidrule(lr){4-5}\cmidrule(lr){6-7}
 Share of completions (\%) & Dec. & Other & Dec. & Other & December & Dec.\ $\times$ 2011--16 \\
\midrule
Under 200 pages & 15.0 & 13.6 & 20.9 & 17.6 & 1.53 (0.12) & 1.70 (0.12) \\
Graphic novels and comics & 4.1 & 4.0 & 6.0 & 5.1 & 0.29 (0.08) & 0.65 (0.09) \\
Novellas and short stories & 6.1 & 4.9 & 8.4 & 6.7 & 1.28 (0.07) & 0.62 (0.08) \\
Children's books & 9.5 & 9.3 & 8.7 & 7.6 & 0.52 (0.10) & 0.37 (0.10) \\
Nonfiction & 16.3 & 16.7 & 13.4 & 12.2 & $-$0.08 (0.10) & 0.71 (0.10) \\
Romance & 37.4 & 36.3 & 42.9 & 45.5 & $-$0.10 (0.13) & $-$1.13 (0.13) \\
Holiday-themed & 3.4 & 0.6 & 3.7 & 0.7 & 3.02 (0.09) & 0.20 (0.09) \\
\bottomrule
\end{tabular}

%% file: sections/06_discussion.tex
\section{Discussion and conclusion}
\label{sec:discussion}

This paper asks whether the shift toward smaller units under a count goal with equal credit grows as the deadline approaches. Research on gamified systems examines the fit between a game goal and its task as a property of the design \citep{liu2017toward,tseng2024rethinking} and has not examined whether the response varies within a goal period. Research on goal proximity shows that users do more as a goal comes closer \citep{kivetz2006goal,goes2016incentive}, but it measures proximity in units and says little about which units users choose when time runs short.

Our findings show that the choice of units follows the deadline. After Goodreads introduced the Reading Challenge, the books that readers finished in December became shorter relative to the same reader's other books, and so did the books that they started in December. The change grew from November to the end of December and was largest on the last day of the year. No comparable change appeared at the ends of other months, where no pledge closes, and the change had largely receded by early January. We call this pattern deadline substitution. Deadline substitution occurs when little time remains before a count goal closes and users who are short of the goal shift toward smaller counted units. Across the platform, the December count of completed books grew relative to the pages those books contained. Against October--November, the count premium rose by \SurgeBooksChg points and the page premium by \SurgePagesChg points, so that shorter books account for \SizeShare\% of the additional rise in the aggregate count. The difference between the two premiums also widened among readers who were active before the launch.

This matters because platforms use counts both to motivate users and to judge whether a goal feature works. A count goal that changes little about the task for most of a goal period can change it in the final days, when users who are short of the goal have the least time left. As count-based goals spread across reading, learning, and fitness platforms, the time at which a count is read may shape what the platform concludes about the activity behind it.

\subsection{Theoretical contributions}
\label{sec:theory}

This paper makes two theoretical contributions. First, we identify the time remaining in a goal period as a boundary condition of research on game goals and task goals. \citet{liu2017toward} ask that game design elements fit the target task, and \citet{tseng2024rethinking} trace maladaptive behavior to a misalignment between the game goal and the task goal. Both examine the fit between the two goals as a property of the design, determined by what the game counts and rewards. In our setting the design did not change during the year. Every finished book earned one unit of credit from January to December. Yet from January through October, the relative length of completed books changed by about one log point or less between the two periods. December books became \MonthChangeDec log points shorter, and the change grew toward the last day of the year. The same credit rule was thus associated with little change in the relative length of books for most of the year and with a clear change in the weeks before the deadline. This pattern indicates that the fit between a game goal and its task can vary within a goal period, and that the time remaining is a condition under which a count goal changes the task. The closing date of a goal is therefore a design element that deserves attention alongside the counted unit. The pattern also offers one possible reason why the survey in \citet{tseng2024rethinking} did not find a direct relationship between perceived misalignment and gamified task maladaptation. A response that is concentrated at the end of a goal period may be difficult to detect with a measure taken at a single point in time.

Second, we distinguish the effort response to goal proximity from the task-choice response. Studies of the goal gradient measure proximity as the number of units that remain and measure the response mainly as the amount of activity \citep{kivetz2006goal,goes2016incentive,vonrechenberg2016goals}. On a knowledge-sharing platform, users whose points approach a round number post more and write longer answers \citep{zhang2023zero}. In these settings users produce each unit, so a nearer goal can raise both the number of contributions and the effort in each. Our results concern a setting in which users choose among existing units of different sizes under equal credit and a fixed deadline. A reader can be one book short of a pledge in June or in late December. Her distance from the goal in units is the same, but the books with which she can close that distance differ. Proximity in time was related to which units readers completed. The result also adds a temporal condition to evidence that counts are associated with smaller contributions. On TripAdvisor, where cumulative badges have no closing date, reviews became shorter after the badges were introduced \citep{zhang2026introduction}. Under the annual pledge, the shorter books arrived mainly in the weeks before the deadline. The contrast with Stack Overflow suggests a boundary condition that future work could test. Where credit depends on how other users judge each contribution, a smaller unit earns less, and a shift toward smaller units should be weaker than under a rule that gives every unit the same credit.

The results also relate to research on goal displacement. That research traces the separation of a measure from its purpose to an employer or agency that evaluates and rewards the measure \citep{merton1940bureaucratic,bohte2000goal,holmstrom1991multitask}, and it documents period-end responses where pay depends on the number \citep{oyer1998fiscal,larkin2014cost}. The Reading Challenge involves no payment and no supervisor. The reader sets the number, and friends can see the progress display. Our evidence is consistent with a separation between the count and the reading it contains under these conditions, because near the deadline the count grew relative to the pages that the counted books contained.

\subsection{Practical implications}
\label{sec:design}

Our findings offer practical implications for the teams that evaluate goal features and for the designers who build them.

For teams that evaluate a count-based goal feature, the results show that the count alone is an incomplete measure near a deadline. A team that judges an annual challenge by the number of items completed near the deadline would overstate the increase in the underlying activity. Relative to October--November, the December premium in daily completions rose by \SurgeBooksChg percentage points across the two periods, while the premium in completed-book pages rose by \SurgePagesChg points. Among readers who were active before the launch, the two figures are \CohBooksChg and \CohPagesChg points. A team can make this comparison with data that a platform already holds. It can report daily completions, the size of the completed units, and their mean size for the weeks around the deadline, and compare these with the same weeks of a period without the feature. Averages over the whole goal period are less informative. In the length sample, December holds \DecShare\% of a year's completions. With the other months unchanged, the December change moves the average length of a year's books by only about \YearImplied\%.

For designers, the results suggest choices that a platform could test. The shift toward shorter books was concentrated in the days before the closing date, so the closing rule is one candidate. A rolling period that starts when a member pledges, or credit for a book in progress when the period ends, would change the value of finishing a book before a common date. The counted unit is another candidate. A goal stated in pages or in reading time would remove the equal credit for books of different lengths, although each alternative unit may create substitutions of its own. Our data do not include any of these designs, and their effects would need to be established in experiments.

Whether shorter books are a concern depends on the purpose of the goal (Section~\ref{sec:mechanism}). A platform that aims to help members finish more titles can count short books in full. A platform that aims to increase the amount of reading needs a measure of that amount. Year-end recommendations of short books \citep{goodreads2016short,goodreads2018short,goodreads2023short} serve the first purpose more clearly than the second. Asking members what they want from a goal would allow a platform to match the counted unit to that purpose.

\subsection{Limitations and future research}
\label{sec:limits}

This study has several limitations that open opportunities for future research. First, the shelf records do not show who joined the challenge or what each member pledged. Our estimates average over participants and non-participants, and the size of the change among participants is unknown. Data that link pledges to reading histories would allow tests based on each reader's distance from the goal. On the same December day, the shift should appear for a reader whom one more short book would bring to the pledge, and it should not appear for a reader who has already met the pledge or cannot reach it. Such data would also show whether readers put off a longer book or add a short book that they would otherwise have skipped. A reader's distance from a round annual total did not work as a substitute for the pledge. In our records, readers who entered December one to three books below a multiple of ten shortened their December books no more than readers who entered it on a multiple or just above one. The difference between the two groups is \RoundBelowDiff log points toward longer books (SE \RoundBelowDiffSE).

Second, the challenge began on one date for all members, and only three pre-launch years are available. The comparison relies on the earlier December pattern as the counterfactual, and standard errors clustered by reader measure sampling precision and not uncertainty about that counterfactual. Breaks placed in 2010 and in 2014 show changes of \PlaceboTen and \PlaceboFourteen log points, which are smaller than the launch estimate of \DiDlp log points but are not zero. Settings in which a goal feature is introduced to some users before others would support stronger causal conclusions. The challenge also combined a pledge, a progress display, a common deadline, and, in later years, year-end messages from the platform. The change was already present in 2011--2012, before those messages, but a design that varies the elements separately would identify the contribution of each.

Third, shelf records describe what readers recorded. The results hold in records updated within a week of the finish and in books with a recorded December start, which argues against late or bulk entry as the main explanation. The start-date evidence covers only books that readers went on to finish and record, and the records cannot separate a change in reading from the prompt recording of short books that would otherwise have gone unrecorded. Records of reading time, such as those kept by e-reading applications, would separate the two and would show how many pages readers read in the final weeks instead of how many pages their finished books contained.

Finally, our comparison is within a reader's year, so it does not capture a response to the count that is spread evenly over all months, and the data end in 2016. The same analysis on more recent data, or on other count goals with fixed periods such as monthly lesson or workout targets, would show how far the pattern generalizes.

%% file: sections/07_appendix.tex
\section{Data source and terms of use}
\label{app:data}

We use three files from the UCSD Book Graph \citep{wan2018item,wan2019fine}. The shelf file contains \NShelf member--book records. The book metadata file describes \NBooksMeta editions, and the work metadata file describes the works that group those editions. The collectors obtained the records from public Goodreads shelves in late 2017, anonymized member and review identifiers, and made the files available for academic use only. We use the anonymized identifiers, reading status, dates, ratings and book metadata. The analysis does not use review text, and we do not redistribute the data.

\section{Variable construction}
\label{app:vars}

\textit{Works and completion dates.} A completion is a shelf record marked as read with a finish date. If a member recorded several editions of one work, we retain the earliest finish. We assign the work to the calendar year of that date. Annual totals count distinct works and can differ from the challenge counter if a member logged a reread or more than one edition. The data do not identify which members pledged or the number of books they pledged to read.

\textit{Daily completion rate.} We divide recorded completions in December by the number of retained December calendar days and construct the October--November rate on the same basis. We compute December's percentage premium over October--November separately for the years before and after the launch, then compare the two premiums. This is a rate across the observed shelves.

\textit{Book length.} We assign each work the median page count across its non-audio editions with 20 to 2,000 pages. If this calculation yields no value, we use the page count of the recorded edition when it falls in the same range. For an audio edition, the work-level measure captures the length of the corresponding text. Records without a qualifying page count are excluded from length analyses. The pages in a month's completions are the assigned pages of works recorded as finished that month. Some of those pages may have been read earlier.

\textit{First-of-month dates.} Finish dates cluster on the first of each month, consistent with entries that specify the month alone. We exclude these records and days from the daily rate comparison and exclude these records from the length regressions. We retain the records when counting distinct works for the year.

\textit{Recording dates.} The date added is the date a work first appeared on any of the member's shelves, which can precede the recorded finish. The date last updated is the date of the last edit visible in the crawl. The within-week update restriction requires this date to fall between the recorded finish and seven days later, inclusive. It gives a bound on the timing of the last edit but does not establish why a member chose to log the work. A valid start date for the completion analysis falls within the 365 days up to and including the reported finish. The same-day concentration measure counts the number of completions a reader assigned to a given date and flags dates with three or more.

\textit{Editions.} We classify an edition as print if the format names a paperback, hardcover, mass-market, board-book or library binding and the edition has no e-book flag. We classify it as an e-book if it has that flag or its format identifies it as a Kindle, Nook, e-book or digital edition.

\textit{Shelf categories.} A book enters a category if one of its 25 most common shelf names matches the corresponding term. Graphic novels and comics use \texttt{graphic-novel}, \texttt{comics}, the whole word \texttt{comic}, or \texttt{manga}. For novellas and short stories, the terms are \texttt{novella}, the stem \texttt{short-\allowbreak stor}, or the whole word \texttt{anthology}. Children's books use \texttt{picture-book}, \texttt{childrens}, \texttt{children-s}, or the whole words \texttt{children} or \texttt{kids}. Poetry uses \texttt{poetry} or the whole word \texttt{poems}. Nonfiction uses \texttt{non-fiction} or \texttt{nonfiction}, and romance uses \texttt{romance}. Holiday titles use \texttt{christmas}, \texttt{xmas}, \texttt{hanukkah}, \texttt{chanukah}, or the whole words \texttt{holiday} or \texttt{holidays}. Whole-word matches use the start or end of the shelf name or a hyphen as a boundary. A book can belong to several categories.

\section{Supplementary evidence on timing, readers and counts}
\label{app:results}

Table~\ref{tab:appendix} examines when the relative shortening of December completions appeared and how the comparison varies across records and readers. Panel~(a) compares three December intervals with completions recorded earlier in the same reader-year. The change after the launch was largest on December~31. Relative to December~2--25, the December~31 gap widened by \ThirtyOneMinusEarly log points (SE \ThirtyOneMinusEarlySE). Panel~(g) uses the same three-day window at all month ends. The change for December~29--31 was \EndDiff log points more negative than the change for the final three days of January--November months (SE \EndDiffSE). In early January the corresponding year-boundary pattern was much smaller. Completions on January~2--10 shifted by $-$\JanChange log points relative to the rest of the reader-year (SE \JanChangeSE, panel~c).

Panel~(b) groups works by their recorded start dates. It includes starts in 2008--2015 that fell after the first of the month and led to a recorded finish within 365 days. Among these works, the December length gap widened by \StartDiDlp log points (SE \StartDiDSE), and by \StartStrictDiDlp log points (SE \StartStrictDiDSE) in the restricted sample. Start dates became more common near the end of the pre-launch period. These estimates describe works with a recorded start and subsequent finish within the observation window.

Panel~(d) shows a more negative December length gap after the launch in each of the three groups defined by the previous year's completion count. Panel~(e) groups reader-years by their eventual recorded total. The estimated difference in the change between those ending on a multiple of ten and those ending one or two books away is $-$\RoundEndDiff log points (SE \RoundEndDiffSE). These are realized totals, so this comparison does not identify proximity to a reader's pledge when a book was chosen. Panel~(f) reports ratings of completed, rated books in 2011--2016. On a five-star scale with a mean of \MeanRating, the within-reader-year December gap was \RatingDec stars (SE \RatingDecSE, 95\% interval \RatingDecLo to \RatingDecHi). Before the launch the gap was \RatingDecPre stars (SE \RatingDecPreSE). Longer books received higher ratings (\RatingLen stars per unit of log length). Holding log length fixed, the post-launch December difference was \RatingDecCtrl stars.

\begin{table}[htbp]
\centering
\caption{Timing, recorded starts, reader volume, ratings and month ends}
\label{tab:appendix}
\footnotesize
\input{tables/tab_appendix}
\par\medskip
\begin{minipage}{0.9\textwidth}\footnotesize
\textit{Notes.} All regressions include reader-year fixed effects and cluster standard errors by reader. Panel~(b) defines years by the start date. Panel~(a) uses three mutually exclusive December intervals and their interactions with 2011--2016, with non-December completions as the reference. Its final two rows report differences between interaction coefficients. Panel~(b) uses 2008--2015 starts with a recorded start date other than the first of the month and a recorded finish within 365 days. Panel~(c) compares January~2--10 with the rest of the reader-year in 2009--2011 and 2012--2016. Panel~(d) estimates Equation~\eqref{eq:did} separately by the reader's number of completions in the preceding year. Panel~(e) compares annual totals at a multiple of ten from 20 to 150 with totals one or two books away. Panel~(f) includes rated completions only. Panel~(g) includes indicators for the last three days of January--November months, December~29--31 and the other days of December, each interacted with 2011--2016. Other January--November days form the reference. The final row uses the last day of each month.
\end{minipage}
\end{table}

Table~\ref{tab:timing} reports three further tests of timing. Panel~(a) estimates the December length gap for each year relative to 2010. Panel~(b) reports, for each year, the difference between books finished on December~26--31 and books finished on December~2--25. Panel~(c) places early January and late December in one regression. Table~\ref{tab:gradient} divides the last two months of the year into the intervals plotted in Figure~\ref{fig:gradient}, for the dates on which books were finished and started. For finish dates it repeats the estimates with equal weight for each reader-year and under two restrictions on recording.

\begin{table}[htbp]
\centering
\caption{Year-by-year estimates and early January against late December}
\label{tab:timing}
\footnotesize
\input{tables/tab_timing}
\par\medskip
\begin{minipage}{0.9\textwidth}\footnotesize
\textit{Notes.} The dependent variable is log book length $\times 100$. All regressions include reader-year fixed effects and cluster standard errors by reader. Panel~(a) interacts the December indicator with each year, with 2010 as the base year. Panel~(b) interacts indicators for December~2--25 and December~26--31 with each year and reports the difference between the two coefficients for that year. Its last row compares the mean of the six challenge years with the mean of the three pre-launch years. Panel~(c) includes indicators for January~2--10, December~29--31 and the other days of December, each interacted with its challenge period, which is 2012--2016 for January and 2011--2016 for December. January~2--10 of 2008 has a separate indicator, so the January comparison is between 2012--2016 and 2009--2011, as in Table~\ref{tab:appendix}.
\end{minipage}
\end{table}

\begin{table}[htbp]
\centering
\caption{Change in relative book length by interval before December 31}
\label{tab:gradient}
\footnotesize
\setlength{\tabcolsep}{4pt}
\input{tables/tab_gradient}
\par\medskip
\begin{minipage}{0.95\textwidth}\footnotesize
\textit{Notes.} The dependent variable is log book length $\times 100$. Each cell is the coefficient on an interval indicator interacted with the challenge period, with January--October books as the reference and reader-year fixed effects. Parentheses contain standard errors clustered by reader. Column~(1) uses the length sample. Column~(2) gives each reader-year equal weight. For each reader-year it takes the mean log length of the books in the interval minus the mean for the reader's January--October books and compares the two periods, with standard errors from 200 reader-level Poisson bootstrap replications. Column~(3) excludes finish dates on which the same reader recorded three or more completions. Column~(4) keeps records that were last updated within a week of the finish, have a start date, and fall on a date with fewer than three completions. Panel~(b) defines years by the start date and uses books started in 2008--2015 on a day other than the first of a month and finished within 365 days.
\end{minipage}
\end{table}

Table~\ref{tab:countsrobust} repeats the comparison of completions and completed-book pages in Section~\ref{sec:subst} for other samples, baselines and weights. Against a January--November baseline, the December premium in completions was \JanNovPre\% before the launch and \JanNovPost\% after it. The daily number of recorded completions rose during each year through 2012 and declined during each year from 2013, so this baseline mixes December with movements over the year. The difference between the two premiums still widened, by \JanNovGapChg points (SE \JanNovGapChgSE).

\begin{table}[htbp]
\centering
\caption{Completions and completed-book pages in December: other samples, baselines and weights}
\label{tab:countsrobust}
\footnotesize
\setlength{\tabcolsep}{4pt}
\input{tables/tab_counts_robust}
\par\medskip
\begin{minipage}{0.95\textwidth}\footnotesize
\textit{Notes.} Panels~(a) and~(b) report the change between 2008--2010 and 2011--2016 in the December premium, in percentage points, for completions, for completed-book pages, and for the difference between the two. The premium is the percentage by which the daily rate in December exceeds the rate in the baseline months. The share from smaller books is defined as in Table~\ref{tab:counts}. It is not reported for the January--November baseline, against which the completion premium fell. Readers active before the launch have at least five completions dated 2009--2010 that were first added to their shelves before January 1, 2011. Panel~(c) takes each reader-year with a completion in October--December, computes December's share of those completions and of their pages, and reports the change in the mean share in percentage points. Parentheses contain standard errors from 200 Poisson bootstrap replications that resample readers with all of their years.
\end{minipage}
\end{table}

\FloatBarrier
\section{Annual totals at round numbers}
\label{app:bunch}

\begin{figure}[htbp]
\centering
\includegraphics[width=\textwidth]{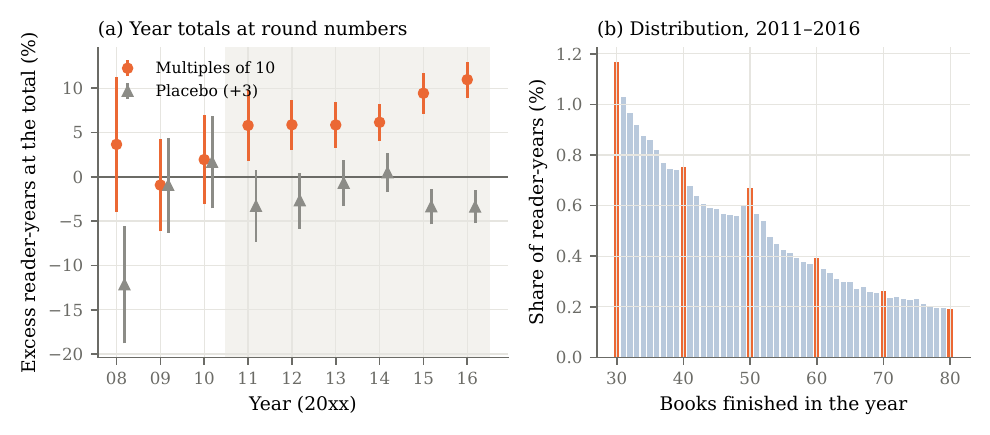}
\caption{Year totals at round numbers of books}
\label{fig:bunch}
\par\medskip
\begin{minipage}{0.95\textwidth}\footnotesize
\textit{Notes.} (a) Excess number of reader-years whose total equals a multiple of ten (20 to 150) relative to totals one or two books away, by year, and the same measure for totals three books above each multiple (placebo). Bars are 95\% intervals from 200 reader-level Poisson bootstrap replications. (b) Distribution of 2011--2016 year totals between 30 and 80, as a share of reader-years with 5 to 160 completions. Highlighted points are multiples of ten.
\end{minipage}
\end{figure}

Round numbers can be personal targets \citep{pope2011round,allen2017reference}. Following the bunching literature \citep{saez2010taxpayers,kleven2016bunching}, we compare the number of reader-years ending exactly on multiples of ten from 20 to 150 with the average number ending one or two books away. Before the launch the excess at these round totals was \BunchPre\%, ranging from \BunchPreYearMin to \BunchPreYearMax\% by year. After the launch it was \BunchPost\%, an increase of \BunchChange percentage points (SE \BunchChangeSE). The excess rose from \BunchTwentyEleven\% in 2011 to \BunchTwentySixteen\% in 2016 (Figure~\ref{fig:bunch}). Totals three books above each multiple changed by \BunchPlaceboChange points (SE \BunchPlaceboChangeSE), and the increase at round totals was \BunchWinMin to \BunchWinMax points using alternative comparison totals (Table~\ref{tab:roundtotals}).

\begin{table}[htbp]
\centering
\caption{Excess reader-years at round annual book totals}
\label{tab:roundtotals}
\footnotesize
\setlength{\tabcolsep}{4pt}
\input{tables/tab_roundtotals}
\par\medskip
\begin{minipage}{0.92\textwidth}\footnotesize
\textit{Notes.} Annual totals count distinct works for reader-years with at least five dated completions, including those dated on the first of a month. Excess mass equals the number of reader-years at a target divided by the average number one or two books away, minus one, expressed as a percentage. The table identifies alternative comparison windows. For multiples of ten, counts are summed across 20, 30, \ldots, 150. The restricted sample requires every book to have been added to the reader's shelves no later than a week after its finish and excludes reader-years with first-of-month finish dates. Parentheses contain standard errors from 200 Poisson bootstrap replications that resample readers with all of their years.
\end{minipage}
\end{table}

Among reader-years with every completion added to the shelves within a week and no first-of-month finish dates, the excess at round totals was \BunchPrecisePost\% after the launch, although the change between the periods is imprecise (\BunchPreciseChange points, SE \BunchPreciseChangeSE). The individual comparisons at exactly 50 books (\BunchFiftyPre to \BunchFiftyPost\%) and exactly 100 (\BunchHundredPre to \BunchHundredPost\%) are also imprecise. Panel~(e) of Table~\ref{tab:appendix} finds limited evidence that the December shortening was larger for reader-years ending exactly on a multiple of ten than for those ending nearby. The distribution is consistent with readers attending to round counts. Reading more, choosing short books, or stopping once a threshold is reached can each generate such a pattern \citep{he2023motivating}.

\FloatBarrier
\section{Alternative explanations for shorter December completions}
\label{app:alternatives}

Table~\ref{tab:predict} lists the alternative explanations for shorter December completions, what each predicts, and the evidence on it.

\begin{table}[htbp]
\centering
\caption{Alternative explanations for shorter December completions and the evidence on each}
\label{tab:predict}
\footnotesize
\begin{tabularx}{\textwidth}{@{}>{\raggedright\arraybackslash}p{0.23\textwidth}>{\raggedright\arraybackslash}X>{\raggedright\arraybackslash}X@{}}
\toprule
Explanation & What it predicts & Evidence \\
\midrule
Seasonal reading and holiday titles & A December gap that is present before the challenge and unchanged by it & The gap widened by \DiDlp log points after the launch. Without holiday titles and romance, the additional shortening is \DiDNoHol\% (Table~\ref{tab:main}) \\
\addlinespace[3pt]
New short releases and new formats & A change confined to new titles or to electronic editions & Books first published by 2009: \DiDOld\%. Print editions: \DiDPrint\% (Table~\ref{tab:main}) \\
\addlinespace[3pt]
A change in who uses the platform & A change that is absent among earlier members & Readers active before the launch: \DiDCohort\%. With reader-by-calendar-month fixed effects: \RMFE\% (Tables~\ref{tab:main} and~\ref{tab:ident}) \\
\addlinespace[3pt]
Year-end messages from the platform & A change confined to the years with such messages & 2011--2012: \SplitEarly\%. Without 2016: \LooSixteen log points (Table~\ref{tab:ident}) \\
\addlinespace[3pt]
Late or batch entry of finish dates & A change that weakens among promptly updated records and without dates that hold several completions & \RecMin to \RecMax\% under the restrictions in Table~\ref{tab:recording}. The change still grows toward the deadline (Table~\ref{tab:gradient}) \\
\addlinespace[3pt]
Finishing or recording short books at the end of any period & The same change at the ends of other months & \MonthEndChg log points at the ends of January--November months, against \DecEndChg on December~29--31 (Table~\ref{tab:appendix}, panel~g) \\
\addlinespace[3pt]
Hurrying through books already under way & No change in the books that readers start & Books started in December became \StartDiD\% shorter (Table~\ref{tab:appendix}, panel~b) \\
\addlinespace[3pt]
Long books held over the deadline & Longer completions in early January, and long December starts finished after December~31 more often & Completions on January~2--10 became \JanChange log points shorter. The link between length and finishing after December~31 weakened (Section~\ref{sec:startsresults}) \\
\addlinespace[3pt]
Prompt recording of short books that would otherwise go unrecorded & A change that persists under every restriction on recording & Not separable from a change in reading with shelf records (Section~\ref{sec:limits}) \\
\bottomrule
\end{tabularx}
\end{table}

%% file: tables/tab_appendix.tex
\begin{tabular}{lcc}
\toprule
 & Estimate & SE \\
\midrule
\multicolumn{3}{l}{\textit{(a) Timing within December: log length $\times 100$ vs.\ non-December completions}} \\
\quad December 2--25 & $-$2.29 & (0.21) \\
\quad December 26--30 & $-$1.80 & (0.33) \\
\quad December 31 & $-$0.19 & (0.66) \\
\quad December 2--25 $\times$ 2011--2016 & $-$2.69 & (0.22) \\
\quad December 26--30 $\times$ 2011--2016 & $-$4.55 & (0.35) \\
\quad December 31 $\times$ 2011--2016 & $-$7.77 & (0.71) \\
\quad Change in (Dec.\ 26--30 $-$ Dec.\ 2--25) & $-$1.86 & (0.38) \\
\quad Change in (Dec.\ 31 $-$ Dec.\ 2--25) & $-$5.09 & (0.73) \\
\multicolumn{3}{l}{\textit{(b) Books started in December (start date recorded)}} \\
\quad Started in December & $-$2.13 & (0.29) \\
\quad Started in December $\times$ 2011--2015 & $-$3.67 & (0.30) \\
\quad Same, records last updated within a week, fewer than 3 per date & $-$3.04 & (0.29) \\
\multicolumn{3}{l}{\textit{(c) Early January (2--10) after a challenge December (2012--2016) vs.\ 2009--2011}} \\
\quad Early January & 0.84 & (0.23) \\
\quad Early January $\times$ after & $-$0.67 & (0.25) \\
\multicolumn{3}{l}{\textit{(d) December $\times$ 2011--2016 by previous-year volume}} \\
\quad Light (1--12 completions) & $-$3.67 & (0.32) \\
\quad Medium (13--40) & $-$3.58 & (0.38) \\
\quad Heavy (41+) & $-$2.66 & (0.49) \\
\multicolumn{3}{l}{\textit{(e) Reader-years ending exactly on a multiple of ten vs.\ one or two away}} \\
\quad December $\times$ ends on a multiple & $-$0.12 & (0.68) \\
\quad December $\times$ 2011--2016 $\times$ ends on a multiple & $-$1.15 & (0.71) \\
\multicolumn{3}{l}{\textit{(f) Rating (1--5 stars), within reader-year, 2011--2016}} \\
\quad December & $-$0.002 & (0.001) \\
\quad December, holding log length fixed & 0.005 & (0.001) \\
\quad Log length & 0.136 & (0.001) \\
\multicolumn{3}{l}{\textit{(g) Ends of months: log length $\times 100$ vs.\ other days of January--November}} \\
\quad Last three days of January--November months & 0.09 & (0.14) \\
\quad Last three days of January--November months $\times$ 2011--2016 & 0.02 & (0.15) \\
\quad December 29--31 $\times$ 2011--2016 & $-$5.59 & (0.44) \\
\quad Difference between the two changes & $-$5.61 & (0.46) \\
\quad Last day of January--November months $\times$ 2011--2016 & 0.10 & (0.26) \\
\bottomrule
\end{tabular}

%% file: tables/tab_timing.tex
\begin{tabular}{lcc}
\toprule
 & Estimate & SE \\
\midrule
\multicolumn{3}{l}{\textit{(a) December length gap by year, relative to 2010}} \\
\quad December (gap in 2010) & $-$2.56 & (0.31) \\
\quad December $\times$ 2008 & $-$0.43 & (0.55) \\
\quad December $\times$ 2009 & 1.67 & (0.42) \\
\quad December $\times$ 2011 & $-$2.50 & (0.38) \\
\quad December $\times$ 2012 & $-$3.02 & (0.35) \\
\quad December $\times$ 2013 & $-$1.79 & (0.34) \\
\quad December $\times$ 2014 & $-$3.32 & (0.33) \\
\quad December $\times$ 2015 & $-$2.57 & (0.33) \\
\quad December $\times$ 2016 & $-$3.35 & (0.33) \\
\quad Joint test, 2008 and 2009 equal to 2010 & \multicolumn{2}{c}{$\chi^2(2)=22.3$, $p<0.001$} \\
\multicolumn{3}{l}{\textit{(b) December 26--31 minus December 2--25, by year}} \\
\quad 2008 & 1.28 & (0.74) \\
\quad 2009 & 0.58 & (0.53) \\
\quad 2010 & 0.67 & (0.53) \\
\quad 2011 & $-$1.85 & (0.50) \\
\quad 2012 & $-$0.66 & (0.32) \\
\quad 2013 & $-$0.68 & (0.28) \\
\quad 2014 & $-$1.17 & (0.25) \\
\quad 2015 & $-$1.86 & (0.25) \\
\quad 2016 & $-$2.81 & (0.25) \\
\quad Mean of 2011--2016 minus mean of 2008--2010 & $-$2.35 & (0.37) \\
\multicolumn{3}{l}{\textit{(c) Early January and late December in one regression}} \\
\quad January 2--10 $\times$ 2012--2016 & $-$0.79 & (0.25) \\
\quad December 29--31 $\times$ 2011--2016 & $-$5.61 & (0.44) \\
\quad Difference between the two changes & $-$4.82 & (0.50) \\
\quad Test that the two changes are equal & \multicolumn{2}{c}{$\chi^2(1)=93.8$, $p<0.001$} \\
\bottomrule
\end{tabular}

%% file: tables/tab_gradient.tex
\begin{tabular}{lcccc}
\toprule
 & (1) & (2) & (3) & (4) \\
 & \makecell{All\\completions} & \makecell{Equal weight for\\each reader-year} & \makecell{Fewer than 3\\per date} & \makecell{Strict\\recording} \\
\midrule
\multicolumn{5}{l}{\textit{(a) Books finished: interval $\times$ 2011--2016}} \\
\quad November 2--15 & $-$0.84 (0.23) & 0.06 (0.23) & $-$0.86 (0.20) & $-$1.13 (0.36) \\
\quad November 16--30 & $-$1.74 (0.24) & $-$0.45 (0.22) & $-$1.54 (0.20) & $-$1.73 (0.37) \\
\quad December 2--10 & $-$2.33 (0.30) & $-$0.82 (0.29) & $-$2.17 (0.26) & $-$2.97 (0.47) \\
\quad December 11--17 & $-$2.90 (0.42) & $-$1.60 (0.30) & $-$2.94 (0.29) & $-$3.80 (0.52) \\
\quad December 18--25 & $-$3.25 (0.34) & $-$1.58 (0.34) & $-$2.97 (0.28) & $-$2.42 (0.53) \\
\quad December 26--30 & $-$4.67 (0.35) & $-$2.24 (0.33) & $-$3.46 (0.30) & $-$4.09 (0.57) \\
\quad December 31 & $-$7.89 (0.71) & $-$4.37 (0.68) & $-$4.74 (0.65) & $-$4.66 (1.24) \\
\quad December 31 minus December 26--30 & $-$3.22 (0.76) & & $-$1.27 (0.70) & $-$0.56 (1.34) \\
\quad December 26--30 minus November 2--15 & $-$3.84 (0.41) & & $-$2.60 (0.35) & $-$2.96 (0.66) \\
\midrule
\multicolumn{5}{l}{\textit{(b) Books started: interval $\times$ 2011--2015}} \\
\quad November 2--15 & $-$1.11 (0.34) & & & \\
\quad November 16--30 & $-$1.53 (0.37) & & & \\
\quad December 2--10 & $-$2.62 (0.47) & & & \\
\quad December 11--17 & $-$3.86 (0.47) & & & \\
\quad December 18--25 & $-$3.55 (0.53) & & & \\
\quad December 26--31 & $-$5.43 (0.53) & & & \\
\quad December 26--31 minus December 2--10 & $-$2.82 (0.66) & & & \\
\bottomrule
\end{tabular}

%% file: tables/tab_counts_robust.tex
\begin{tabular}{lcccc}
\toprule
 & \multicolumn{3}{c}{Change in the December premium} & \\
\cmidrule(lr){2-4}
 & Completions & Pages & Difference & \makecell{Share from\\smaller\\books (\%)} \\
\midrule
\multicolumn{5}{l}{\textit{(a) Baseline: October--November}} \\
\quad All readers (Table~\ref{tab:counts}) & 3.9 (0.6) & 2.1 (0.7) & 1.7 (0.2) & 44 (10) \\
\quad Readers active before the launch & 3.5 (0.9) & 1.3 (0.8) & 2.2 (0.3) & 62 (21) \\
\quad Readers with 20+ completions in both periods & 2.7 (0.9) & 0.7 (0.9) & 2.1 (0.3) & 75 (51) \\
\multicolumn{5}{l}{\textit{(b) All readers, other baseline months}} \\
\quad September--November & 3.7 (0.6) & 2.1 (0.6) & 1.6 (0.2) & 42 (10) \\
\quad November & 4.6 (0.6) & 3.1 (0.7) & 1.4 (0.3) & 30 (8) \\
\quad October & 3.2 (0.7) & 1.2 (0.7) & 2.0 (0.3) & 63 (23) \\
\quad January--November & $-$8.8 (0.7) & $-$11.4 (0.7) & 2.6 (0.2) & -- \\
\midrule
 & \multicolumn{3}{c}{Change in December's share of October--December} & \\
\cmidrule(lr){2-4}
 & Completions & Pages & Difference & \\
\midrule
\multicolumn{5}{l}{\textit{(c) Equal weight for each reader-year}} \\
\quad All readers & 0.27 (0.14) & 0.11 (0.14) & 0.16 (0.02) & \\
\quad Readers active before the launch & 0.00 (0.15) & $-$0.24 (0.16) & 0.24 (0.03) & \\
\bottomrule
\end{tabular}

%% file: tables/tab_roundtotals.tex
\begin{tabular}{lccc}
\toprule
 & 2008--2010 & 2011--2016 & Change \\
\midrule
\multicolumn{4}{l}{\textit{Excess reader-years at the year total (\%)}} \\
\quad Multiples of 10 (20--150) & 1.3 (1.6) & 8.1 (0.6) & 6.7 (1.7) \\
\quad \quad neighbors $\pm1$ only & 2.2 (1.8) & 7.4 (0.6) & 5.2 (1.9) \\
\quad \quad neighbors $\pm1$ to $\pm3$ & 1.3 (1.6) & 8.4 (0.5) & 7.1 (1.7) \\
\quad Placebo: multiples of 10 plus 3 & $-$2.0 (1.7) & $-$2.2 (0.5) & $-$0.2 (1.7) \\
\quad Exactly 12 & $-$4.8 (1.8) & $-$0.8 (0.7) & 4.0 (1.9) \\
\quad Exactly 24 & 0.5 (3.1) & 0.9 (0.9) & 0.4 (3.2) \\
\quad Exactly 25 & $-$0.2 (3.1) & 5.4 (1.0) & 5.6 (3.2) \\
\quad Exactly 50 & 12.3 (6.9) & 18.1 (1.6) & 5.8 (7.0) \\
\quad Exactly 52 & $-$10.1 (5.6) & $-$0.2 (1.6) & 9.9 (5.9) \\
\quad Exactly 100 & 10.1 (14.0) & 27.0 (3.4) & 16.9 (14.1) \\
\quad Multiples of 10, every book added within a week & $-$0.4 (5.2) & 6.6 (1.2) & 7.0 (5.4) \\
\quad Reader-years (5+ completions) & 107,177 & 1,013,483 & \\
\bottomrule
\end{tabular}

%% file: main.bbl
\begin{thebibliography}{75}
\providecommand{\natexlab}[1]{#1}
\providecommand{\url}[1]{\texttt{#1}}
\expandafter\ifx\csname urlstyle\endcsname\relax
  \providecommand{\doi}[1]{doi: #1}\else
  \providecommand{\doi}{doi: \begingroup \urlstyle{rm}\Url}\fi

\bibitem[Allen et~al.(2017)Allen, Dechow, Pope, and Wu]{allen2017reference}
Eric~J. Allen, Patricia~M. Dechow, Devin~G. Pope, and George Wu.
\newblock Reference-dependent preferences: Evidence from marathon runners.
\newblock \emph{Management Science}, 63\penalty0 (6):\penalty0 1657--1672,
  2017.
\newblock \doi{10.1287/mnsc.2015.2417}.

\bibitem[Anderson et~al.(2013)Anderson, Huttenlocher, Kleinberg, and
  Leskovec]{anderson2013steering}
Ashton Anderson, Daniel Huttenlocher, Jon Kleinberg, and Jure Leskovec.
\newblock Steering user behavior with badges.
\newblock In \emph{Proceedings of the 22nd International Conference on World
  Wide Web}, pages 95--105, 2013.
\newblock \doi{10.1145/2488388.2488398}.

\bibitem[Blanchard and Palazzolo(2025)]{blanchard2025game}
Simon~J. Blanchard and Mike Palazzolo.
\newblock Game over? {A}ssessing the impact of gamification discontinuation on
  mobile banking behaviors.
\newblock \emph{Marketing Science}, 44\penalty0 (3):\penalty0 546--565, 2025.
\newblock \doi{10.1287/mksc.2023.0345}.

\bibitem[Bohte and Meier(2000)]{bohte2000goal}
John Bohte and Kenneth~J. Meier.
\newblock Goal displacement: Assessing the motivation for organizational
  cheating.
\newblock \emph{Public Administration Review}, 60\penalty0 (2):\penalty0
  173--182, 2000.
\newblock \doi{10.1111/0033-3352.00075}.

\bibitem[Bojd et~al.(2022)Bojd, Song, Tan, and Yan]{bojd2022gamified}
Behnaz Bojd, Xiaolong Song, Yong Tan, and Xiangbin Yan.
\newblock Gamified challenges in online weight-loss communities.
\newblock \emph{Information Systems Research}, 33\penalty0 (2):\penalty0
  718--736, 2022.
\newblock \doi{10.1287/isre.2021.1081}.

\bibitem[Bonezzi et~al.(2011)Bonezzi, Brendl, and De~Angelis]{bonezzi2011stuck}
Andrea Bonezzi, C.~Miguel Brendl, and Matteo De~Angelis.
\newblock Stuck in the middle: The psychophysics of goal pursuit.
\newblock \emph{Psychological Science}, 22\penalty0 (5):\penalty0 607--612,
  2011.
\newblock \doi{10.1177/0956797611404899}.

\bibitem[Burtch et~al.(2018)Burtch, Hong, Bapna, and
  Griskevicius]{burtch2018stimulating}
Gordon Burtch, Yili Hong, Ravi Bapna, and Vladas Griskevicius.
\newblock Stimulating online reviews by combining financial incentives and
  social norms.
\newblock \emph{Management Science}, 64\penalty0 (5):\penalty0 2065--2082,
  2018.
\newblock \doi{10.1287/mnsc.2016.2715}.

\bibitem[Campbell(1979)]{campbell1979assessing}
Donald~T. Campbell.
\newblock Assessing the impact of planned social change.
\newblock \emph{Evaluation and Program Planning}, 2\penalty0 (1):\penalty0
  67--90, 1979.
\newblock \doi{10.1016/0149-7189(79)90048-X}.

\bibitem[Chan et~al.(2026)Chan, Mo, Nian, and Zhang]{chan2026contest}
Jason Chan, Jiahui Mo, Tingting Nian, and Nila Zhang.
\newblock Contest or contract: Assessing the effectiveness of contests in
  online labor markets.
\newblock \emph{Management Science}, 2026.
\newblock \doi{10.1287/mnsc.2024.07082}.

\bibitem[Chapkovski et~al.(2026)Chapkovski, Khapko, and
  Zoican]{chapkovski2026trading}
Philipp Chapkovski, Mariana Khapko, and Marius Zoican.
\newblock Trading gamification and investor behavior.
\newblock \emph{Management Science}, 72\penalty0 (1):\penalty0 32--56, 2026.
\newblock \doi{10.1287/mnsc.2022.02650}.

\bibitem[Chen and Wang(2026)]{chen2026gamification}
Chongyang Chen and Yao-Yu Wang.
\newblock How gamification goes wrong: Understanding the maladaptive goal
  orientation in gamified learning systems.
\newblock \emph{Internet Research}, 36\penalty0 (2):\penalty0 572--594, 2026.
\newblock \doi{10.1108/intr-07-2024-1111}.

\bibitem[Chen et~al.(2022)Chen, Baird, and Straub]{chen2022impact}
Langtao Chen, Aaron Baird, and Detmar Straub.
\newblock The impact of hierarchical privilege levels and non-hierarchical
  incentives on continued contribution in online {Q\&A} communities: A
  motivational model of gamification goals.
\newblock \emph{Decision Support Systems}, 153:\penalty0 113667, 2022.
\newblock \doi{10.1016/j.dss.2021.113667}.

\bibitem[Choe et~al.(2014)Choe, Lee, Lee, Pratt, and
  Kientz]{choe2014understanding}
Eun~Kyoung Choe, Nicole~B. Lee, Bongshin Lee, Wanda Pratt, and Julie~A. Kientz.
\newblock Understanding {Quantified-Selfers}' practices in collecting and
  exploring personal data.
\newblock In \emph{Proceedings of the SIGCHI Conference on Human Factors in
  Computing Systems}, pages 1143--1152, 2014.
\newblock \doi{10.1145/2556288.2557372}.

\bibitem[Courty and Marschke(2004)]{courty2004empirical}
Pascal Courty and Gerald Marschke.
\newblock An empirical investigation of gaming responses to explicit
  performance incentives.
\newblock \emph{Journal of Labor Economics}, 22\penalty0 (1):\penalty0 23--56,
  2004.
\newblock \doi{10.1086/380402}.

\bibitem[Dai et~al.(2014)Dai, Milkman, and Riis]{dai2014fresh}
Hengchen Dai, Katherine~L. Milkman, and Jason Riis.
\newblock The fresh start effect: Temporal landmarks motivate aspirational
  behavior.
\newblock \emph{Management Science}, 60\penalty0 (10):\penalty0 2563--2582,
  2014.
\newblock \doi{10.1287/mnsc.2014.1901}.

\bibitem[Dera(2024)]{dera2024embarking}
Jeroen Dera.
\newblock Embarking on the online reading challenge: Adolescents' participation
  motives, gains and impacts on reading routines.
\newblock \emph{Literacy}, 58\penalty0 (3):\penalty0 301--311, 2024.
\newblock \doi{10.1111/lit.12380}.

\bibitem[Dong et~al.(2020)Dong, Huang, Hou, and Liu]{dong2020continuous}
Lingfeng Dong, Liqiang Huang, Jinghui~(Jove) Hou, and Yuan Liu.
\newblock Continuous content contribution in virtual community: The role of
  status-standing on motivational mechanisms.
\newblock \emph{Decision Support Systems}, 132:\penalty0 113283, 2020.
\newblock \doi{10.1016/j.dss.2020.113283}.

\bibitem[Espeland and Sauder(2007)]{espeland2007rankings}
Wendy~Nelson Espeland and Michael Sauder.
\newblock Rankings and reactivity: How public measures recreate social worlds.
\newblock \emph{American Journal of Sociology}, 113\penalty0 (1):\penalty0
  1--40, 2007.
\newblock \doi{10.1086/517897}.

\bibitem[Etkin(2016)]{etkin2016hidden}
Jordan Etkin.
\newblock The hidden cost of personal quantification.
\newblock \emph{Journal of Consumer Research}, 42\penalty0 (6):\penalty0
  967--984, 2016.
\newblock \doi{10.1093/jcr/ucv095}.

\bibitem[Gallus(2017)]{gallus2017fostering}
Jana Gallus.
\newblock Fostering public good contributions with symbolic awards: A
  large-scale natural field experiment at {Wikipedia}.
\newblock \emph{Management Science}, 63\penalty0 (12):\penalty0 3999--4015,
  2017.
\newblock \doi{10.1287/mnsc.2016.2540}.

\bibitem[Gao et~al.(2025)Gao, Liu, and Kumar]{gao2025clocking}
Yi~Gao, Dengpan Liu, and Subodha Kumar.
\newblock Clocking in or not? {O}ptimal design of a novel gamified business
  model in online learning.
\newblock \emph{Information Systems Research}, 36\penalty0 (2):\penalty0
  847--870, 2025.
\newblock \doi{10.1287/isre.2021.0138}.

\bibitem[Goes et~al.(2016)Goes, Guo, and Lin]{goes2016incentive}
Paulo~B. Goes, Chenhui Guo, and Mingfeng Lin.
\newblock Do incentive hierarchies induce user effort? {E}vidence from an
  online knowledge exchange.
\newblock \emph{Information Systems Research}, 27\penalty0 (3):\penalty0
  497--516, 2016.
\newblock \doi{10.1287/isre.2016.0635}.

\bibitem[Goodhart(1984)]{goodhart1984monetary}
C.~A.~E. Goodhart.
\newblock \emph{Monetary Theory and Practice: The {UK} Experience}.
\newblock Macmillan, London, 1984.
\newblock \doi{10.1007/978-1-349-17295-5}.

\bibitem[{Goodreads}(2011)]{goodreads2011challenge}
{Goodreads}.
\newblock 2011 {Reading Challenge}.
\newblock Goodreads Blog, January 10, 2011.
\newblock URL
  \url{https://www.goodreads.com/blog/show/260-2011-reading-challenge}.

\bibitem[{Goodreads}(2013{\natexlab{a}})]{goodreads2013join}
{Goodreads}.
\newblock Join the 2013 {Reading Challenge}.
\newblock Goodreads Blog, January 1, 2013{\natexlab{a}}.
\newblock URL
  \url{https://www.goodreads.com/blog/show/405-join-the-2013-reading-challenge}.

\bibitem[{Goodreads}(2013{\natexlab{b}})]{goodreads2013yearinbooks}
{Goodreads}.
\newblock 2013 - {Your} {Year in Books}!
\newblock Goodreads Blog, December 19, 2013{\natexlab{b}}.
\newblock URL
  \url{https://www.goodreads.com/blog/show/447-2013---your-year-in-books}.

\bibitem[{Goodreads}(2016)]{goodreads2016short}
{Goodreads}.
\newblock 25 short books to help you meet your 2016 {Reading Challenge} goal.
\newblock Goodreads Blog, December 5, 2016.
\newblock URL
  \url{https://www.goodreads.com/blog/show/752-25-short-books-to-help-you-meet-your-2016-reading-challenge-goal}.

\bibitem[{Goodreads}(2018)]{goodreads2018short}
{Goodreads}.
\newblock 44 short books to help you reach your {Reading Challenge} goal.
\newblock Goodreads Blog, November 28, 2018.
\newblock URL
  \url{https://www.goodreads.com/blog/show/1441-44-short-books-to-help-you-reach-your-reading-challenge-goal}.

\bibitem[{Goodreads}(2023)]{goodreads2023short}
{Goodreads}.
\newblock Very short books to finish your {Reading Challenge} strong.
\newblock Goodreads Blog, October 25, 2023.
\newblock URL
  \url{https://www.goodreads.com/blog/show/2683-very-short-books-to-finish-your-reading-challenge-strong}.

\bibitem[Hamari(2017)]{hamari2017badges}
Juho Hamari.
\newblock Do badges increase user activity? {A} field experiment on the effects
  of gamification.
\newblock \emph{Computers in Human Behavior}, 71:\penalty0 469--478, 2017.
\newblock \doi{10.1016/j.chb.2015.03.036}.

\bibitem[Hamari et~al.(2014)Hamari, Koivisto, and Sarsa]{hamari2014does}
Juho Hamari, Jonna Koivisto, and Harri Sarsa.
\newblock Does gamification work? -- {A} literature review of empirical studies
  on gamification.
\newblock In \emph{Proceedings of the 47th Hawaii International Conference on
  System Sciences}, pages 3025--3034, 2014.
\newblock \doi{10.1109/HICSS.2014.377}.

\bibitem[He et~al.(2023)He, Luo, Tang, Wu, and Zhang]{he2023motivating}
Liuyi He, Jifeng Luo, Yisong Tang, Zhiyan Wu, and Han Zhang.
\newblock Motivating user-generated content: The unintended consequences of
  incentive thresholds.
\newblock \emph{MIS Quarterly}, 47\penalty0 (3):\penalty0 1015--1044, 2023.
\newblock \doi{10.25300/MISQ/2022/17369}.

\bibitem[Heath et~al.(1999)Heath, Larrick, and Wu]{heath1999goals}
Chip Heath, Richard~P. Larrick, and George Wu.
\newblock Goals as reference points.
\newblock \emph{Cognitive Psychology}, 38\penalty0 (1):\penalty0 79--109, 1999.
\newblock \doi{10.1006/cogp.1998.0708}.

\bibitem[Ho et~al.(2023)Ho, Liu, and Wang]{ho2023fun}
Yi-Jen~(Ian) Ho, Siyuan Liu, and Lei Wang.
\newblock Fun shopping: A randomized field experiment on gamification.
\newblock \emph{Information Systems Research}, 34\penalty0 (2):\penalty0
  766--785, 2023.
\newblock \doi{10.1287/isre.2022.1147}.

\bibitem[Holmstr{\"o}m and Milgrom(1991)]{holmstrom1991multitask}
Bengt Holmstr{\"o}m and Paul Milgrom.
\newblock Multitask principal--agent analyses: Incentive contracts, asset
  ownership, and job design.
\newblock \emph{The Journal of Law, Economics, and Organization}, 7\penalty0
  (Special Issue):\penalty0 24--52, 1991.
\newblock \doi{10.1093/jleo/7.special_issue.24}.

\bibitem[Huang et~al.(2019)Huang, Burtch, Gu, Hong, Liang, Wang, Fu, and
  Yang]{huang2019motivating}
Ni~Huang, Gordon Burtch, Bin Gu, Yili Hong, Chen Liang, Kanliang Wang, Dongpu
  Fu, and Bo~Yang.
\newblock Motivating user-generated content with performance feedback: Evidence
  from randomized field experiments.
\newblock \emph{Management Science}, 65\penalty0 (1):\penalty0 327--345, 2019.
\newblock \doi{10.1287/mnsc.2017.2944}.

\bibitem[Hull(1932)]{hull1932goal}
Clark~L. Hull.
\newblock The goal-gradient hypothesis and maze learning.
\newblock \emph{Psychological Review}, 39\penalty0 (1):\penalty0 25--43, 1932.
\newblock \doi{10.1037/h0072640}.

\bibitem[Hydari et~al.(2023)Hydari, Adjerid, and Striegel]{hydari2023health}
Muhammad~Zia Hydari, Idris Adjerid, and Aaron~D. Striegel.
\newblock Health wearables, gamification, and healthful activity.
\newblock \emph{Management Science}, 69\penalty0 (7):\penalty0 3920--3938,
  2023.
\newblock \doi{10.1287/mnsc.2022.4581}.

\bibitem[Jafari et~al.(2020)Jafari, Sabri, and Bahrak]{jafari2020investigating}
Yasaman Jafari, Nazanin Sabri, and Behnam Bahrak.
\newblock Investigating the effects of {Goodreads}' challenges on individuals'
  reading habits.
\newblock arXiv:2012.03932, 2020.

\bibitem[Jensen et~al.(2022)Jensen, Wright, Durcikova, and
  Karumbaiah]{jensen2022improving}
Matthew~L. Jensen, Ryan~T. Wright, Alexandra Durcikova, and Shamya Karumbaiah.
\newblock Improving phishing reporting using security gamification.
\newblock \emph{Journal of Management Information Systems}, 39\penalty0
  (3):\penalty0 793--823, 2022.
\newblock \doi{10.1080/07421222.2022.2096551}.

\bibitem[Kerr(1975)]{kerr1975folly}
Steven Kerr.
\newblock On the folly of rewarding {A}, while hoping for {B}.
\newblock \emph{Academy of Management Journal}, 18\penalty0 (4):\penalty0
  769--783, 1975.
\newblock \doi{10.2307/255378}.

\bibitem[{Khern-am-nuai} et~al.(2018){Khern-am-nuai}, Kannan, and
  Ghasemkhani]{khernamnuai2018extrinsic}
Warut {Khern-am-nuai}, Karthik Kannan, and Hossein Ghasemkhani.
\newblock Extrinsic versus intrinsic rewards for contributing reviews in an
  online platform.
\newblock \emph{Information Systems Research}, 29\penalty0 (4):\penalty0
  871--892, 2018.
\newblock \doi{10.1287/isre.2017.0750}.

\bibitem[Kivetz et~al.(2006)Kivetz, Urminsky, and Zheng]{kivetz2006goal}
Ran Kivetz, Oleg Urminsky, and Yuhuang Zheng.
\newblock The goal-gradient hypothesis resurrected: Purchase acceleration,
  illusionary goal progress, and customer retention.
\newblock \emph{Journal of Marketing Research}, 43\penalty0 (1):\penalty0
  39--58, 2006.
\newblock \doi{10.1509/jmkr.43.1.39}.

\bibitem[Kleven(2016)]{kleven2016bunching}
Henrik~Jacobsen Kleven.
\newblock Bunching.
\newblock \emph{Annual Review of Economics}, 8\penalty0 (1):\penalty0 435--464,
  2016.
\newblock \doi{10.1146/annurev-economics-080315-015234}.

\bibitem[Koch and Nafziger(2011)]{koch2011self}
Alexander~K. Koch and Julia Nafziger.
\newblock Self-regulation through goal setting.
\newblock \emph{The Scandinavian Journal of Economics}, 113\penalty0
  (1):\penalty0 212--227, 2011.
\newblock \doi{10.1111/j.1467-9442.2010.01641.x}.

\bibitem[Koo and Fishbach(2008)]{koo2008dynamics}
Minjung Koo and Ayelet Fishbach.
\newblock Dynamics of self-regulation: How (un)accomplished goal actions affect
  motivation.
\newblock \emph{Journal of Personality and Social Psychology}, 94\penalty0
  (2):\penalty0 183--195, 2008.
\newblock \doi{10.1037/0022-3514.94.2.183}.

\bibitem[Larkin(2014)]{larkin2014cost}
Ian Larkin.
\newblock The cost of high-powered incentives: Employee gaming in enterprise
  software sales.
\newblock \emph{Journal of Labor Economics}, 32\penalty0 (2):\penalty0
  199--227, 2014.
\newblock \doi{10.1086/673371}.

\bibitem[Leung et~al.(2023)Leung, Santhanam, Kwok, and Yue]{leung2023could}
Alvin Chung~Man Leung, Radhika Santhanam, Ron Chi-Wai Kwok, and Wei~Thoo Yue.
\newblock Could gamification designs enhance online learning through
  personalization? {L}essons from a field experiment.
\newblock \emph{Information Systems Research}, 34\penalty0 (1):\penalty0
  27--49, 2023.
\newblock \doi{10.1287/isre.2022.1123}.

\bibitem[Liang and Lin(2023)]{liang2023online}
Chih-Chin Liang and Yu-Wen Lin.
\newblock Online promotion effects under time limitation - {A} study of survey
  and physiological signals.
\newblock \emph{Decision Support Systems}, 170:\penalty0 113963, 2023.
\newblock \doi{10.1016/j.dss.2023.113963}.

\bibitem[Liu et~al.(2017)Liu, Santhanam, and Webster]{liu2017toward}
De~Liu, Radhika Santhanam, and Jane Webster.
\newblock Toward meaningful engagement: A framework for design and research of
  gamified information systems.
\newblock \emph{MIS Quarterly}, 41\penalty0 (4):\penalty0 1011--1034, 2017.
\newblock \doi{10.25300/MISQ/2017/41.4.01}.

\bibitem[Locke and Latham(2002)]{locke2002building}
Edwin~A. Locke and Gary~P. Latham.
\newblock Building a practically useful theory of goal setting and task
  motivation: A 35-year odyssey.
\newblock \emph{American Psychologist}, 57\penalty0 (9):\penalty0 705--717,
  2002.
\newblock \doi{10.1037/0003-066X.57.9.705}.

\bibitem[Merton(1940)]{merton1940bureaucratic}
Robert~K. Merton.
\newblock Bureaucratic structure and personality.
\newblock \emph{Social Forces}, 18\penalty0 (4):\penalty0 560--568, 1940.
\newblock \doi{10.2307/2570634}.

\bibitem[Moldon et~al.(2021)Moldon, Strohmaier, and
  Wachs]{moldon2021gamification}
Lukas Moldon, Markus Strohmaier, and Johannes Wachs.
\newblock How gamification affects software developers: Cautionary evidence
  from a natural experiment on {GitHub}.
\newblock In \emph{Proceedings of the IEEE/ACM 43rd International Conference on
  Software Engineering}, pages 549--561, 2021.
\newblock \doi{10.1109/ICSE43902.2021.00058}.

\bibitem[Ord{\'o}{\~n}ez et~al.(2009)Ord{\'o}{\~n}ez, Schweitzer, Galinsky, and
  Bazerman]{ordonez2009goals}
Lisa~D. Ord{\'o}{\~n}ez, Maurice~E. Schweitzer, Adam~D. Galinsky, and Max~H.
  Bazerman.
\newblock Goals gone wild: The systematic side effects of overprescribing goal
  setting.
\newblock \emph{Academy of Management Perspectives}, 23\penalty0 (1):\penalty0
  6--16, 2009.
\newblock \doi{10.5465/amp.2009.37007999}.

\bibitem[Oyer(1998)]{oyer1998fiscal}
Paul Oyer.
\newblock Fiscal year ends and nonlinear incentive contracts: The effect on
  business seasonality.
\newblock \emph{The Quarterly Journal of Economics}, 113\penalty0 (1):\penalty0
  149--185, 1998.
\newblock \doi{10.1162/003355398555559}.

\bibitem[Palikot et~al.(2026)Palikot, Agrawal, Kanodia, and
  Athey]{palikot2026contests}
Emil Palikot, Keshav Agrawal, Ayush Kanodia, and Susan Athey.
\newblock Contests, gamification, and persistent engagement in educational
  technology.
\newblock \emph{Quantitative Marketing and Economics}, 24\penalty0
  (1):\penalty0 8, 2026.
\newblock \doi{10.1007/s11129-026-09311-3}.

\bibitem[Pope and Simonsohn(2011)]{pope2011round}
Devin Pope and Uri Simonsohn.
\newblock Round numbers as goals: Evidence from baseball, {SAT} takers, and the
  lab.
\newblock \emph{Psychological Science}, 22\penalty0 (1):\penalty0 71--79, 2011.
\newblock \doi{10.1177/0956797610391098}.

\bibitem[Saez(2010)]{saez2010taxpayers}
Emmanuel Saez.
\newblock Do taxpayers bunch at kink points?
\newblock \emph{American Economic Journal: Economic Policy}, 2\penalty0
  (3):\penalty0 180--212, 2010.
\newblock \doi{10.1257/pol.2.3.180}.

\bibitem[Shankar(2022)]{shankar2022online}
Ramesh Shankar.
\newblock Online reputational loss aversion: Empirical evidence from
  {StackOverflow}.com.
\newblock \emph{Decision Support Systems}, 158:\penalty0 113793, 2022.
\newblock \doi{10.1016/j.dss.2022.113793}.

\bibitem[Strathern(1997)]{strathern1997improving}
Marilyn Strathern.
\newblock `{I}mproving ratings': Audit in the {British University} system.
\newblock \emph{European Review}, 5\penalty0 (3):\penalty0 305--321, 1997.
\newblock \doi{10.1002/(SICI)1234-981X(199707)5:3<305::AID-EURO184>3.0.CO;2-4}.

\bibitem[Stratopoulos and Ye(2024)]{stratopoulos2024engagement}
Theophanis~C. Stratopoulos and Hua~(Jonathan) Ye.
\newblock Engagement and crowding-out effects of leaderboard gamification on
  medical crowdfunding.
\newblock \emph{Journal of Management Information Systems}, 41\penalty0
  (3):\penalty0 866--891, 2024.
\newblock \doi{10.1080/07421222.2024.2376379}.

\bibitem[Thelwall and Kousha(2017)]{thelwall2017goodreads}
Mike Thelwall and Kayvan Kousha.
\newblock Goodreads: A social network site for book readers.
\newblock \emph{Journal of the Association for Information Science and
  Technology}, 68\penalty0 (4):\penalty0 972--983, 2017.
\newblock \doi{10.1002/asi.23733}.

\bibitem[Tobon et~al.(2020)Tobon, Ruiz-Alba, and
  García-Madariaga]{tobon2020gamification}
Sandra Tobon, José~L. Ruiz-Alba, and Jesús García-Madariaga.
\newblock Gamification and online consumer decisions: Is the game over?
\newblock \emph{Decision Support Systems}, 128:\penalty0 113167, 2020.
\newblock \doi{10.1016/j.dss.2019.113167}.

\bibitem[Tseng et~al.(2024)Tseng, Sun, Santhanam, Lu, and
  Thatcher]{tseng2024rethinking}
Shih-Lun~``Allen'' Tseng, Heshan Sun, Radhika Santhanam, Shuya Lu, and Jason~B.
  Thatcher.
\newblock Rethinking gamification failure: A model and investigation of
  gamified system maladaptive behaviors.
\newblock \emph{Information Systems Research}, 35\penalty0 (4):\penalty0
  1743--1765, 2024.
\newblock \doi{10.1287/isre.2021.0284}.

\bibitem[von Rechenberg et~al.(2016)von Rechenberg, Gutt, and
  Kundisch]{vonrechenberg2016goals}
Tobias von Rechenberg, Dominik Gutt, and Dennis Kundisch.
\newblock Goals as reference points: Empirical evidence from a virtual reward
  system.
\newblock \emph{Decision Analysis}, 13\penalty0 (2):\penalty0 153--171, 2016.
\newblock \doi{10.1287/deca.2016.0331}.

\bibitem[Wan and McAuley(2018)]{wan2018item}
Mengting Wan and Julian McAuley.
\newblock Item recommendation on monotonic behavior chains.
\newblock In \emph{Proceedings of the 12th ACM Conference on Recommender
  Systems}, pages 86--94, 2018.
\newblock \doi{10.1145/3240323.3240369}.

\bibitem[Wan et~al.(2019)Wan, Misra, Nakashole, and McAuley]{wan2019fine}
Mengting Wan, Rishabh Misra, Ndapa Nakashole, and Julian McAuley.
\newblock Fine-grained spoiler detection from large-scale review corpora.
\newblock In \emph{Proceedings of the 57th Annual Meeting of the Association
  for Computational Linguistics}, pages 2605--2610, 2019.
\newblock \doi{10.18653/v1/P19-1248}.

\bibitem[Wang et~al.(2026)Wang, Zhang, and Ho]{wang2026game}
Lei Wang, Yifan Zhang, and Yi-Jen~(Ian) Ho.
\newblock Game for brainstorm: The impact of a badge system on knowledge
  sharing.
\newblock \emph{Information Systems Research}, 37\penalty0 (2):\penalty0
  716--735, 2026.
\newblock \doi{10.1287/isre.2023.0091}.

\bibitem[Wang et~al.(2022)Wang, Liu, and Xiao]{wang2022which}
Ning Wang, Yang Liu, and Shengsheng Xiao.
\newblock Which feedback matters? {The} role of expressions and valence in
  continuous high-quality knowledge contribution in the online {Q\&A}
  community.
\newblock \emph{Decision Support Systems}, 156:\penalty0 113750, 2022.
\newblock \doi{10.1016/j.dss.2022.113750}.

\bibitem[Warner and Havens(1968)]{warner1968goal}
W.~Keith Warner and A.~Eugene Havens.
\newblock Goal displacement and the intangibility of organizational goals.
\newblock \emph{Administrative Science Quarterly}, 12\penalty0 (4):\penalty0
  539--555, 1968.
\newblock \doi{10.2307/2391532}.

\bibitem[Yang et~al.(2023)Yang, Goh, Teo, and Tan]{yang2023compete}
Yang Yang, Khim~Yong Goh, Hock~Hai Teo, and Sharon S.~L. Tan.
\newblock Compete with me? {T}he impact of online gamified competition on
  exercise behavior.
\newblock \emph{Journal of the Association for Information Systems},
  24\penalty0 (3):\penalty0 912--935, 2023.
\newblock \doi{10.17705/1jais.00806}.

\bibitem[Zhang et~al.(2026)Zhang, Ye, Li, and Zhang]{zhang2026introduction}
Baojun Zhang, Xin Ye, Panpan Li, and Zili Zhang.
\newblock The introduction of an incentive hierarchy on an online review
  platform: Theory and evidence from {TripAdvisor}.
\newblock \emph{Decision Support Systems}, 211:\penalty0 114776, 2026.
\newblock \doi{10.1016/j.dss.2026.114776}.

\bibitem[Zhang et~al.(2023{\natexlab{a}})Zhang, Jiang, Zhang, Kang, Lowry, and
  Zhang]{zhang2023explaining}
Jun Zhang, Qiqi Jiang, Wenping Zhang, Lele Kang, Paul~Benjamin Lowry, and Xiong
  Zhang.
\newblock Explaining the outcomes of social gamification: A longitudinal field
  experiment.
\newblock \emph{Journal of Management Information Systems}, 40\penalty0
  (2):\penalty0 401--439, 2023{\natexlab{a}}.
\newblock \doi{10.1080/07421222.2023.2196776}.

\bibitem[Zhang et~al.(2023{\natexlab{b}})Zhang, Shao, Benitez, and
  Zhang]{zhang2023improve}
Lin Zhang, Zhen Shao, Jose Benitez, and Rui Zhang.
\newblock How to improve user engagement and retention in mobile payment: A
  gamification affordance perspective.
\newblock \emph{Decision Support Systems}, 168:\penalty0 113941,
  2023{\natexlab{b}}.
\newblock \doi{10.1016/j.dss.2023.113941}.

\bibitem[Zhang et~al.(2023{\natexlab{c}})Zhang, Zhu, Xu, and Ma]{zhang2023zero}
Mingyue Zhang, Tiancheng Zhu, Yu~Xu, and Baojun Ma.
\newblock Zero is hero: Round number effects on knowledge-sharing platforms.
\newblock \emph{Information \& Management}, 60\penalty0 (6):\penalty0 103833,
  2023{\natexlab{c}}.
\newblock \doi{10.1016/j.im.2023.103833}.

\end{thebibliography}
